\documentclass[journal,twoside]{IEEEtran}
\usepackage[T1]{fontenc}
\usepackage{amsmath,amssymb,amsthm,mathtools,bm}
\usepackage{graphicx,booktabs}
\usepackage{cite}
\usepackage{url}
\usepackage[hidelinks]{hyperref}
\makeatletter
\if@twocolumn\else\fi
\makeatother
\hypersetup{pdfauthor={Ahmad Khan},pdftitle={The CRB-Rate Region of MIMO Integrated Sensing and Communication: Exact Structure and Second-Order Asymptotics in the Coherence Length}}

\newtheorem{theorem}{Theorem}
\newtheorem{proposition}{Proposition}
\newtheorem{lemma}{Lemma}
\newtheorem{corollary}{Corollary}
\theoremstyle{definition}
\newtheorem{definition}{Definition}
\newtheorem{assumption}{Assumption}
\newtheorem{example}{Example}
\theoremstyle{remark}
\newtheorem{remark}{Remark}

\newcommand{\C}{\mathbb{C}}
\newcommand{\R}{\mathbb{R}}
\newcommand{\E}{\mathbb{E}}
\newcommand{\Hm}[1]{\mathbb{H}_{#1}}
\newcommand{\Hp}[1]{\mathbb{H}_{#1}^{+}}
\newcommand{\bX}{\mathbf{X}}
\newcommand{\bY}{\mathbf{Y}}
\newcommand{\bZ}{\mathbf{Z}}
\newcommand{\bH}{\mathbf{H}}
\newcommand{\bQ}{\mathbf{Q}}
\newcommand{\bS}{\mathbf{S}}
\newcommand{\bA}{\mathbf{A}}
\newcommand{\bB}{\mathbf{B}}
\newcommand{\bI}{\mathbf{I}}
\newcommand{\bW}{\mathbf{W}}
\newcommand{\bV}{\mathbf{V}}
\newcommand{\bU}{\mathbf{U}}
\newcommand{\bG}{\mathbf{G}}
\newcommand{\bD}{\mathbf{D}}
\newcommand{\bR}{\mathbf{R}}
\newcommand{\bK}{\mathbf{K}}
\newcommand{\bDelta}{\bm{\Delta}}
\newcommand{\bPhi}{\bm{\Phi}}
\newcommand{\bXi}{\bm{\Xi}}
\newcommand{\tR}{\widetilde{\mathbf{R}}}
\newcommand{\mR}{\overline{\mathbf{R}}}
\newcommand{\mA}{\overline{\mathbf{A}}}
\newcommand{\Rnu}{\mathbf{R}_{\nu}}
\newcommand{\herm}{\mathsf{H}}
\DeclareMathOperator{\tr}{tr}
\DeclareMathOperator{\Tr}{Tr}
\DeclareMathOperator{\Cov}{Cov}
\DeclareMathOperator{\Var}{Var}
\DeclareMathOperator{\diag}{diag}

\newcommand{\St}{\mathsf{St}}
\newcommand{\CW}{\mathcal{CW}}
\newcommand{\cH}{\mathcal{H}}
\newcommand{\cV}{\mathcal{V}}
\newcommand{\cB}{\mathcal{B}}
\newcommand{\cN}{\mathcal{N}}

\newcommand{\IT}{\mathcal{I}_T}
\newcommand{\kT}{\kappa_T}
\newcommand{\hG}{\mathsf{h}}
\newcommand{\KL}{\mathsf{D}}
\newcommand{\Fzo}{{}_0\widetilde{F}_1}
\newcommand{\eps}{\epsilon}
\newcommand{\doi}[1]{doi:~\href{https://doi.org/#1}{\nolinkurl{#1}}}

\begin{document}

\title{The CRB--Rate Region of MIMO Integrated Sensing and Communication: Exact Structure and Second-Order Asymptotics in the Coherence Length}

\author{Ahmad~Khan%
\thanks{The author is with Ericsson Canada, 349 Terry Fox Drive, Kanata K2K~2V6.}}

\markboth{A.~Khan}{The CRB--Rate Region of MIMO ISAC to Second Order}

\maketitle

\begin{abstract}
In multi-antenna integrated sensing and communication, one block of $T$ channel uses carries data and probes a target; the Cram\'er--Rao bound for sensing is governed by the block's sample covariance, whereas the rate requires a random block. Closed-form results exist only at the two corner points of the resulting tradeoff region. This paper determines the boundary to second order in $T$ for a fixed channel, under a regularity condition. We show that the channel acts on a block only through a receive-side Gram matrix, that without loss of optimality the sample covariance is a deterministic function of its image at the receiver, and that the mutual information splits exactly into a Gram term and a semi-unitary term given by a Bessel function of matrix argument. We then prove that semi-unitary signalling with received covariance $\mathbf{A}$ falls short of $T\log\det(\mathbf{I}+\mathbf{A})$ by $\kappa(\mathbf{A})+o(1)$ nats at every signal-to-noise ratio, where $\kappa(\mathbf{A})$ is a Kullback--Leibler divergence between Gaussian laws. The main theorem states that, under this condition, the optimal weighted objective at sensing price $\nu$ equals its covariance-level upper bound minus $\Gamma(\nu)/T+o(1/T)$, where $\Gamma(\nu)$ is the value of a finite-dimensional convex program, solved by per-mode water-filling for target-response estimation; dithering the sample covariance on the scale $T^{-1/2}$ achieves this expansion. We also derive the fixed-$T$ rate of semi-unitary signalling at high signal-to-noise ratio; its constant differs from both existing expressions when the rank exceeds one. Numerical boundaries for single-antenna receivers agree with the theory.
\end{abstract}


\section{Introduction}\label{sec:intro}

\IEEEPARstart{I}{ntegrated} sensing and communication (ISAC) lets one transmitted waveform serve two purposes: it carries data to a communication receiver and, at the same time, illuminates a target whose echo is processed by a sensing receiver that knows the waveform \cite{liu2022jsac,liu2022survey}. The two purposes pull the waveform in different directions. A known, well-conditioned waveform is best for estimation; a random one is needed for communication. Information-theoretic formulations of this conflict go back to the capacity--distortion tradeoff for state-dependent channels with generalized feedback \cite{kobayashi2018,ahmadipour2024}. For the multi-antenna Gaussian model in which the sensing parameter stays constant over a block of $T$ channel uses, Xiong \emph{et al.}\ \cite{xiong2023} introduced the \emph{CRB--rate region}: the set of pairs of achievable rate and Miller--Chang-type Cram\'er--Rao bound (CRB) \cite{miller1978}, the latter being the CRB for a known waveform averaged over the waveform distribution.

The structure found in \cite{xiong2023} is the \emph{deterministic--random tradeoff}. The CRB depends on a block $\bX\in\C^{M\times T}$ only through its sample covariance $\tR=T^{-1}\bX\bX^{\herm}$ and is convex in it, so sensing prefers $\tR$ to be deterministic. At the sensing-optimal corner point the optimal waveform is therefore semi-unitary (a fixed matrix square root times a uniformly distributed point of a Stiefel manifold), and its rate is known at high signal-to-noise ratio (SNR). At the communication-optimal corner point the waveform is Gaussian and $\tR$ is Wishart distributed. Between the two corners, \cite{xiong2023} gives an outer bound based on Jensen's inequality and inner bounds built from Gaussian and semi-unitary signalling with time sharing; the boundary itself is not determined there. Later work has added a rate--distortion view of the same tradeoff \cite{liu2023isit}, the sensing-optimal point for general metrics \cite{xiong2024icassp}, an overview \cite{xiong2024torch}, sensing bounds that do not need regularity conditions \cite{mohajer2025}, precoders designed for random signals \cite{lu2024}, constellation designs \cite{shao2026}, the noncoherent setting \cite{yang2026} and the diversity--multiplexing tradeoff under sensing-optimal waveforms \cite{du2026}, which includes a high-SNR limit of their mutual information (Remark~\ref{rem:xiong}); covariance-level CRB--rate tradeoffs, which ignore the randomness of $\tR$, are treated in \cite{liu2022crb,hua2024}.

The closest results to ours are due to Wang, Wang and Caire. In \cite{wwc2026} they derive variational optimality conditions for the input law of the multi-antenna problem, show that no continuous law with full support is optimal away from the communication-optimal point, and compute the boundary numerically for small dimensions with a Blahut--Arimoto-type algorithm; they conclude that an analytical description of the boundary remains to be found. In \cite{wwc2026b} they solve the case of a single transmit antenna in detail: the waveform matters only through its energy, the optimal energy law under an average-power constraint is discrete, and the range of the tradeoff parameter over which a single mass point is optimal is identified. The extension to spatially coupled multi-antenna waveforms is left open there.

Guo \emph{et al.}\ \cite{guo2025icc,guo2026twc} consider one transmit and one receive antenna and a Bayesian CRB that depends on a block of $L$ symbols through its energy; this is the case $M=N=1$, $T=L$ of the model studied here. They state that the symbols of a boundary-achieving block are independent and identically distributed \cite[Prop.~2]{guo2026twc}, and thereby reduce the problem to the law of one symbol, with the cost evaluated at $L$ times the energy of that symbol. They show that this law is circularly symmetric, compute it with a modified Blahut--Arimoto algorithm and give closed forms at the two end points; \cite{guo2026amp} adds an amplitude constraint, under which the amplitude of the symbol takes finitely many values. For $L>1$ this reduction changes the problem, because the cost of a block depends on its total energy and not on the energies of its symbols separately. At the sensing-optimal point, for instance, independent constant-modulus symbols and a block that is uniformly distributed on a sphere have the same deterministic energy and hence the same CRB; the rate per channel use of the former does not depend on $L$, whereas that of the latter is at least as large by Theorem~\ref{thm:gram} and approaches capacity as $L$ grows by Theorem~\ref{thm:kappa}. In the block model the boundary computed in \cite{guo2025icc,guo2026twc} is achievable, by Jensen's inequality applied to the block energy, but it is not the boundary of the region when $L>1$.

This paper takes the coherence length $T$ as the large parameter. It is known qualitatively that the tradeoff disappears as $T\to\infty$, because a Gaussian block then has a nearly deterministic sample covariance \cite{xiong2023,xiong2024torch}. We quantify how it disappears: for fixed numbers of antennas and a fixed channel, we determine the boundary of the CRB--rate region up to terms of order $1/T$, with matching converse and achievability, for a general convex CRB functional, under the regularity condition that the covariance-level optimum is positive definite and the CRB is strictly convex near it. Second order here refers to the coherence length, with coding over many blocks and vanishing error probability. It should not be confused with analyses at finite code length and fixed error probability, which exist for other ISAC models \cite{nikbakht2024,shen2023icc,shen2026}. In the bistatic model of \cite{shen2026}, for instance, a single codeword is sent over a quasi-static fading channel to a receiver that decodes it and estimates the fading coefficient; the tradeoff arises there because that receiver does not know the codeword, and achievability bounds and an approximate converse are given at fixed code length.

\subsection{Contributions}

\begin{enumerate}
\item \emph{Exact structure (Section~\ref{sec:exact}).} For a right-unitarily invariant input the mutual information is a functional of the law of the $N\times N$ output Gram matrix alone, and it splits exactly into the information that the Gram matrix carries about the sample covariance and the mutual information of semi-unitary signalling (Theorem~\ref{thm:gram}). Without loss of optimality, the sample covariance is a deterministic function of its image $\bH\tR\bH^{\herm}$ at the receiver. For a single-antenna receiver this leaves a scalar random variable, the energy sent in the direction of the user, whatever the number of transmit antennas (Corollary~\ref{cor:miso}); for one transmit antenna this is the reduction used in \cite{wwc2026b}. The semi-unitary mutual information has an exact expression through the Bessel function ${}_0\widetilde F_1$ of matrix argument (Proposition~\ref{prop:exactsu}).
\item \emph{The semi-unitary deficit (Section~\ref{sec:deficit}).} With received covariance $\bA$, semi-unitary signalling achieves $T\log\det(\bI+\bA)-\kappa(\bA)+o(1)$ nats per block as $T\to\infty$, where $\kappa(\bA)$ is the divergence between two centred Gaussian laws on Hermitian matrices and has a closed form in the eigenvalues of $\bA$ (Theorem~\ref{thm:kappa}). The result holds at every SNR and uniformly on compact sets.
\item \emph{High SNR at fixed $T$ (Section~\ref{sec:highsnr}).} We derive the expansion of the semi-unitary mutual information as the SNR grows with $T$ fixed, starting from the exact formula (Proposition~\ref{prop:highsnr}). For rank one it coincides with \cite[Th.~1]{xiong2023}. For higher rank it has the form of the limit obtained in \cite{du2026} by a volume argument, but its constant term differs from the one given there by $\frac{r(r-1)}{2}\log2$, and from that of \cite[Th.~1]{xiong2023} by more; Monte Carlo evaluation of the exact formula agrees with ours (Table~\ref{tab:highsnr}).
\item \emph{Second-order characterization (Section~\ref{sec:second}).} For every sensing price $\nu>0$ at which the covariance-level optimum is positive definite and the CRB is locally strictly convex (Assumption~\ref{ass:reg}), the optimal value of rate minus $\nu$ times CRB equals the covariance-level bound minus $\Gamma(\nu)/T+o(1/T)$ (Theorem~\ref{thm:second}). The statement is uniform over families of prices and costs on which the assumption holds with common constants, and therefore covers costs that depend on $T$. The constant $\Gamma(\nu)$ is the value of a convex program over the covariance of an order-$T^{-1/2}$ fluctuation of the sample covariance; it is the smallest achievable sum of a Gaussian divergence at the receiver and a curvature penalty at the sensor. The boundary itself follows in parametric form and at its smooth points (Corollary~\ref{cor:boundary}), and at corner points of the outer bound (Corollary~\ref{cor:corner}).
\item \emph{Closed forms (Section~\ref{sec:closed}).} For the target-response model of \cite{xiong2023} the program decouples over the modes of the channel. Each mode keeps a share of its Wishart variance given by a water-filling rule and freezes above a threshold price (Proposition~\ref{prop:wf}). When the channel is isotropic the boundary is explicit (Corollary~\ref{cor:iso}). For every finite price the second-order constant $\Gamma(\nu)$ stays bounded as the SNR grows, whereas the semi-unitary deficit grows like $\log\mathrm{SNR}$, which is the loss of degrees of freedom at the sensing-optimal point.
\item \emph{Finite-$T$ schemes and numerical evidence (Sections~\ref{sec:closed} and~\ref{sec:numerics}).} Two input families implement the dithering principle with rigorous finite-$T$ rate bounds. Numerical solutions for single-antenna receivers agree with the theorem, and on a $4\times4$ example with the parameters of \cite{xiong2023} the new inputs improve on time sharing between the two classical schemes.
\end{enumerate}

\subsection{Techniques}

The converse combines three ingredients: the Gram representation, a maximum-entropy bound for the Gram matrix with exact first and second moments, and a splitting of an arbitrary input law into a part concentrated near the optimal covariance and a remainder whose contribution is shown to be negligible through a refined mixture bound. It needs no limit theorem. Achievability uses a Gaussian perturbation of the sample covariance, a linear-estimation lower bound on the information carried by the Gram matrix and, for the semi-unitary part, an entropic central limit theorem for noncentral complex Wishart matrices that holds uniformly in the noncentrality parameter; we obtain the latter from a block decomposition, a local limit theorem and the entropy power inequality.

\subsection{Notation}

$\Hm{n}$ is the real vector space of $n\times n$ Hermitian matrices with inner product $\langle\mathbf{F},\mathbf{G}\rangle=\tr(\mathbf{F}\mathbf{G})$ and $\Hp{n}$ the cone of positive semidefinite matrices; $\mathbf{F}\succeq\mathbf{G}$ is the Loewner order. Differential entropies of $\Hm{n}$-valued random matrices refer to the Lebesgue measure induced by this inner product (dimension $n^2$). Linear maps on $\Hm{n}$ are written in calligraphic letters, $\Tr$ and $\det$ of such maps are those of an $n^2$-dimensional real operator, and the covariance operator $\bm\Sigma$ of a random $\bW\in\Hm{n}$ is defined by $\langle\bDelta,\bm\Sigma\bDelta'\rangle=\Cov(\langle\bDelta,\bW\rangle,\langle\bDelta',\bW\rangle)$. $\St(m,T)=\{\bQ\in\C^{m\times T}:\bQ\bQ^{\herm}=\bI_m\}$ is the complex Stiefel manifold and ``uniform'' on it means the unitarily invariant probability measure. $\CW_N(T,\bI;\bm\Omega)$ is the law of $(\mathbf{M}_0+\bZ)(\mathbf{M}_0+\bZ)^{\herm}$ for $\mathbf{M}_0\in\C^{N\times T}$ with $\mathbf{M}_0\mathbf{M}_0^{\herm}=\bm\Omega$ and $\bZ$ having independent $\mathcal{CN}(0,1)$ entries. Logarithms are natural and information is measured in nats unless bits are stated. We write $\phi(\tau)=\tau-1-\log\tau$ and, for positive definite operators $\mathcal{K},\mathcal{L}$ on $\Hm{N}$,
\begin{equation}\label{eq:gdiv}
\KL(\mathcal{K}\,\|\,\mathcal{L})=\tfrac12\bigl[\Tr(\mathcal{L}^{-1}\mathcal{K})-N^2-\log\det(\mathcal{L}^{-1}\mathcal{K})\bigr].
\end{equation}
This is the Kullback--Leibler divergence between the centred Gaussian laws on $\Hm{N}$ with covariance operators $\mathcal{K}$ (first argument) and $\mathcal{L}$ (second argument).

\section{Model and Problem Statement}\label{sec:model}

\subsection{Channel and Sensing Model}

A transmitter with $M$ antennas sends a block $\bX\in\C^{M\times T}$ over a coherence interval of $T$ channel uses. A communication receiver with $N$ antennas observes
\begin{equation}\label{eq:channel}
\bY=\bH\bX+\bZ ,
\end{equation}
where $\bZ\in\C^{N\times T}$ has independent $\mathcal{CN}(0,1)$ entries and $\bH\in\C^{N\times M}$ is fixed and known to the transmitter and the receiver. The noise variance is normalised to one, so that powers are signal-to-noise ratios. A sensing receiver co-located with the transmitter knows $\bX$ and observes a noisy echo that depends on a parameter which stays constant during the block and is redrawn from block to block. The sample covariance of the block is
\begin{equation}
\tR=\tfrac1T\,\bX\bX^{\herm}\in\Hp{M},
\end{equation}
and the transmit power constraint is $\E\tr\tR\le P$. (In \cite{xiong2023} the sample covariance is written $\mathbf{R}_X$ and its mean $\widetilde{\mathbf{R}}_X$.)

Following \cite{xiong2023}, sensing performance is measured by the Bayesian CRB for a known waveform, averaged over the waveform. For the models considered there the Bayesian Fisher information matrix is affine in $\tR$, so that the CRB of a block is a convex function $c(\tR)$ of its sample covariance.

\begin{assumption}\label{ass:c}
The sensing cost of a block is $c(\tR)$, where $c\colon\Hp{M}\to(0,\infty]$ is convex and lower semicontinuous. The sensing performance of an input law $P_{\bX}$ is $\E\,c(\tR)$.
\end{assumption}

\begin{example}[Target response matrix]\label{ex:tr}
The sensing receiver has $N_{\mathrm s}$ antennas and observes $\bY_{\mathrm s}=\bH_{\mathrm s}\bX+\bZ_{\mathrm s}$, where $\bH_{\mathrm s}\in\C^{N_{\mathrm s}\times M}$ has independent $\mathcal{CN}(0,\sigma_{\mathrm p}^2)$ entries and $\bZ_{\mathrm s}$ independent $\mathcal{CN}(0,\sigma_{\mathrm s}^2)$ entries. The Bayesian CRB for $\bH_{\mathrm s}$, which here equals the minimum mean-square error, is
\begin{equation}\label{eq:ctr}
c(\tR)=\kappa_{\mathrm s}\tr\bigl(\tR+\delta\bI\bigr)^{-1},\qquad \kappa_{\mathrm s}=\frac{\sigma_{\mathrm s}^2N_{\mathrm s}}{T},\quad\delta=\frac{\sigma_{\mathrm s}^2}{\sigma_{\mathrm p}^2T}.
\end{equation}
\end{example}

\subsection{The CRB--Rate Region}

The message is encoded over many blocks. With blocks drawn independently from a law $P_{\bX}$, the rate $T^{-1}I(\bX;\bY)$ nats per channel use is achievable at average sensing cost $\E\,c(\tR)$ \cite{xiong2023}. The sensing cost and the power are functions of the channel input alone, so this is channel coding over a block-memoryless channel with two input cost constraints, and the usual converse shows that no code does better at that cost and power.

\begin{definition}\label{def:region}
For a coherence length $T$, a pair $(\eps,R)$ is achievable if there is a law $P_{\bX}$ on $\C^{M\times T}$ with $\E\tr\tR\le P$, $\E\,c(\tR)\le\eps$ and $T^{-1}I(\bX;\bY)\ge R$. The boundary of the CRB--rate region is
\begin{equation}
R_T(\eps)=\sup\Bigl\{\tfrac1T I(\bX;\bY):\ \E\tr\tR\le P,\ \E\,c(\tR)\le\eps\Bigr\},
\end{equation}
and for a sensing price $\nu\ge0$ its support function is
\begin{equation}\label{eq:VT}
V_T(\nu)=\sup\Bigl\{\tfrac1T I(\bX;\bY)-\nu\,\E\,c(\tR):\ \E\tr\tR\le P\Bigr\}.
\end{equation}
\end{definition}

Mutual information is concave in the input law and the two costs are linear in it. Hence $R_T$ is concave and nondecreasing, $V_T$ is convex and nonincreasing, and $V_T(\nu)=\sup_{\eps}\{R_T(\eps)-\nu\eps\}$. Knowing $V_T(\nu)$ for all $\nu$ is equivalent to knowing the region.

\subsection{The Covariance-Level Bound and Two Classical Schemes}

For $\bR\in\Hp{M}$ let
\begin{align}
C(\bR)&=\log\det(\bI+\bH\bR\bH^{\herm}),\\
\ell_\nu(\bR)&=C(\bR)-\nu\,c(\bR),
\end{align}
and, with maxima over $\bR\in\Hp{M}$,
\begin{align}
R_{\mathrm{out}}(\eps)&=\max\bigl\{C(\bR):\ \tr\bR\le P,\ c(\bR)\le\eps\bigr\},\label{eq:Rout}\\
\ell^\star(\nu)&=\max\bigl\{\ell_\nu(\bR):\ \tr\bR\le P\bigr\}.\label{eq:lstar}
\end{align}

\begin{lemma}[Jensen outer bound \cite{xiong2023}]\label{lem:outer}
For every $T$, $R_T(\eps)\le R_{\mathrm{out}}(\eps)$ and $V_T(\nu)\le\ell^\star(\nu)$.
\end{lemma}

\begin{IEEEproof}
Let $\mR=\E\tR$ and let $\mathbf{x}_t$, $\mathbf{y}_t$ be the columns of $\bX$ and $\bY$. The entropy of $\bY$ is at most the sum of the entropies of its columns, and $h(\mathbf{y}_t)$ is at most the entropy of a Gaussian vector with the same second-moment matrix $\bI+\bH\,\E[\mathbf{x}_t\mathbf{x}_t^{\herm}]\,\bH^{\herm}$ (which dominates the covariance matrix of $\mathbf{y}_t$). These matrices average to $\bI+\bH\mR\bH^{\herm}$ over $t$, and $\log\det$ is concave; this gives $I(\bX;\bY)\le T\,C(\mR)$. By Jensen's inequality $\E\,c(\tR)\ge c(\mR)$, and $\tr\mR\le P$.
\end{IEEEproof}

Two schemes are classical. \emph{Gaussian signalling} with covariance $\bR$ draws the columns of $\bX$ independently from $\mathcal{CN}(0,\bR)$. Its rate is $C(\bR)$ \cite{telatar1999}, but $\tR$ is Wishart distributed and its sensing cost $\E\,c(\tR)$ exceeds $c(\bR)$. \emph{Semi-unitary signalling} with covariance $\bR$ sends $\bX=(T\bR)^{1/2}\bQ$ with $\bQ$ uniform on $\St(M,T)$. Then $\tR=\bR$ with probability one and the sensing cost is $c(\bR)$, the least possible for mean $\bR$, but the rate is below $C(\bR)$. Time sharing between the two gives a segment in the $(\eps,R)$ plane. Both gaps vanish as $T\to\infty$; the rest of the paper determines at which rate, and what replaces time sharing.

\section{Exact Structure at Finite $T$}\label{sec:exact}

Throughout this section $T\ge\max(M,N)$. Proofs are in Appendix~\ref{app:exact}.

\subsection{Gram Representation}

An input law is called right-unitarily invariant if $\bX\bV$ has the same law as $\bX$ for every unitary $\bV\in\C^{T\times T}$. Let $\bS=\bY\bY^{\herm}$ be the Gram matrix of the output, $\bS_0=\bZ\bZ^{\herm}$ that of the noise, and for a random $\bS\in\Hp{N}$ with a density put
\begin{equation}\label{eq:hG}
\hG(\bS)=h(\bS)+(T-N)\,\E\log\det\bS .
\end{equation}
For $\bA\in\Hp{N}$ define
\begin{equation}\label{eq:IT}
\IT(\bA)=\hG(\bS_{\bA})-\hG(\bS_0),\qquad \bS_{\bA}\sim\CW_N(T,\bI;T\bA).
\end{equation}

\begin{theorem}[Gram representation]\label{thm:gram}
\begin{enumerate}
\item[(i)] For every input law there is a right-unitarily invariant input law with the same law of $\tR$ and at least the same mutual information.
\item[(ii)] If $P_{\bX}$ is right-unitarily invariant, then
\begin{equation}\label{eq:gramMI}
I(\bX;\bY)=\hG(\bS)-\hG(\bS_0),
\end{equation}
and, conditionally on $\bX$, $\bS\sim\CW_N(T,\bI;T\bH\tR\bH^{\herm})$.
\item[(iii)] A right-unitarily invariant $\bX$ has the law of $(T\tR)^{1/2}\bQ$ with $\bQ$ uniform on $\St(M,T)$ and independent of $\tR$, and
\begin{equation}\label{eq:decomp}
I(\bX;\bY)=I(\tR;\bS)+\E\,\IT\bigl(\bH\tR\bH^{\herm}\bigr).
\end{equation}
The quantity $\IT(\bA)$ is the mutual information of semi-unitary signalling whose received covariance is $\bA$: if $\tR=\bR$ is deterministic, $I(\bX;\bY)=\IT(\bH\bR\bH^{\herm})$.
\item[(iv)] Let $\bX$ be right-unitarily invariant, $\bA=\bH\tR\bH^{\herm}$ and $\widehat{\bR}=\E[\tR\mid\bA]$. The input $(T\widehat{\bR})^{1/2}\bQ$ has the same mutual information and power as $\bX$, and $\E\,c(\widehat{\bR})\le\E\,c(\tR)$.
\end{enumerate}
\end{theorem}

Parts (i)--(iii) say that the channel sees a block only through the $N\times N$ matrix $\bS$, whose conditional law is noncentral Wishart, and that the rate has two sources: the randomness of the sample covariance, read off from the Gram matrix, and the uniformly distributed ``direction'' $\bQ$. Symmetrisation as in (i) is classical for unitarily invariant channels \cite{marzetta1999,hochwald2000} and is used for one transmit antenna in \cite{wwc2026b}; for a deterministic sample covariance, the optimality of the uniform law on the corresponding Stiefel manifold is shown in \cite{du2026}. Part (iv) removes all randomness of the sample covariance that the receiver cannot see: without loss of optimality one may restrict attention to inputs with
\begin{equation}
\tR=r(\bA),\qquad \bH\,r(\bA)\,\bH^{\herm}=\bA,
\end{equation}
with a random $\bA\in\Hp{N}$ and a deterministic (measurable) map $r$, since by (i) and (iv) every input can be replaced by one of this form with the same power, at least the same mutual information and at most the same sensing cost. The search space is thus the set of laws on $\Hp{N}$ together with a lifting $r$, whatever $M$ and $T$. No claim is made that the suprema defining $R_T$ and $V_T$ are attained.

\subsection{Semi-Unitary Signalling Exactly}

For $\bXi\in\C^{m\times T}$ let
\begin{equation}\label{eq:F01def}
\Fzo\bigl(T;\bXi\bXi^{\herm}\bigr)=\int_{\St(m,T)}\exp\bigl(2\,\mathrm{Re}\tr(\bXi\bQ^{\herm})\bigr)\,\mu(d\bQ),
\end{equation}
$\mu$ being the uniform law. This is the Bessel-type hypergeometric function of Hermitian matrix argument \cite{james1964}; it depends on $\bXi\bXi^{\herm}$ only through its nonzero eigenvalues $x_1,\dots,x_n$ and, when these are distinct, has the determinantal form \cite{gross1989}
\begin{equation}\label{eq:F01det}
\Fzo\bigl(T;\bXi\bXi^{\herm}\bigr)=\frac{\det\bigl[x_j^{\,n-i}\,{}_0F_1(T-i+1;x_j)\bigr]_{i,j=1}^{n}}{\prod_{i<j}(x_i-x_j)},
\end{equation}
with ${}_0F_1(b;x)=\Gamma(b)\,x^{(1-b)/2}I_{b-1}(2\sqrt{x})$ and $I_{b}$ the modified Bessel function.

\begin{proposition}[Exact semi-unitary information]\label{prop:exactsu}
For $\bA\in\Hp{N}$,
\begin{equation}\label{eq:exactsu}
\IT(\bA)=2T\tr\bA-\E\log\Fzo\bigl(T;\,T\bA^{1/2}\bS_{\bA}\bA^{1/2}\bigr),
\end{equation}
where $\bS_{\bA}\sim\CW_N(T,\bI;T\bA)$. For $N=1$ and $\bA=a$,
\begin{equation}\label{eq:exactsph}
\IT(a)=2Ta-\E\log{}_0F_1(T;Tas),
\end{equation}
with $s$ noncentral chi-square: $s=\|\sqrt{Ta}\,\mathbf{e}_1+\mathbf{z}\|^2$, $\mathbf{z}\sim\mathcal{CN}(0,\bI_T)$.
\end{proposition}

Equation \eqref{eq:exactsu} is the normalising constant of the matrix Langevin (von Mises--Fisher) posterior of $\bQ$ \cite{khatri1977}; closed-form output densities for isotropic unitary inputs are familiar from noncoherent channels \cite{hassibi2002}, and \eqref{eq:exactsph} is the complex form of the single-sphere input studied in \cite{dytso2019}. The value of \eqref{eq:exactsu} here is practical: with \eqref{eq:F01det} the rate of semi-unitary signalling can be computed at any SNR by Monte Carlo over $\bS_{\bA}$ with $N\times N$ determinants, without approximation. All ``exact'' semi-unitary rates in Section~\ref{sec:numerics} are obtained in this way.

\subsection{Single-Antenna Receiver}

\begin{corollary}[Scalar reduction]\label{cor:miso}
Let $N=1$, $\bH=\mathbf{h}^{\herm}$, $g=\|\mathbf{h}\|^2>0$ and $\hat{\mathbf{h}}=\mathbf{h}/\|\mathbf{h}\|$. Without loss of optimality, inputs can be taken of the form $\bX=(T\,r(q))^{1/2}\bQ$, where $q=\hat{\mathbf{h}}^{\herm}\tR\hat{\mathbf{h}}\ge0$ is a scalar random variable, $r$ is a deterministic map and $\bQ$ is uniform on $\St(M,T)$ and independent of $q$: every input can be replaced by one of this form with the same power, at least the same mutual information and at most the same sensing cost. For such inputs
\begin{equation}\label{eq:misorate}
I(\bX;\bY)=I(q;s)+\E\,\IT(gq),
\end{equation}
where, given $q$, $s$ is noncentral chi-square as in Proposition~\ref{prop:exactsu} with $a=gq$. For the cost \eqref{eq:ctr} one may take $r(q)=q\,\hat{\mathbf{h}}\hat{\mathbf{h}}^{\herm}+\rho\,(\bI-\hat{\mathbf{h}}\hat{\mathbf{h}}^{\herm})$ with a deterministic $\rho\ge0$, and $R_T(\eps)$ is the value of
\begin{equation}\label{eq:scalarproblem}
\begin{aligned}
\sup_{P_q,\ \rho\ge0}\quad&\tfrac1T\bigl[I(q;s)+\E\,\IT(gq)\bigr]\\
\text{s.t.}\quad&\E\Bigl[\frac{\kappa_{\mathrm s}}{q+\delta}\Bigr]+\frac{(M-1)\kappa_{\mathrm s}}{\rho+\delta}\le\eps,\\
&\E\,q+(M-1)\rho\le P .
\end{aligned}
\end{equation}
\end{corollary}

Only the energy sent towards the user needs to be random; the energy sent in the $M-1$ directions that the user does not see is deterministic and serves sensing alone. For $M=1$ this is the type of scalar problem analysed in \cite{wwc2026b}, where the optimal law of the energy is shown to be discrete. We use \eqref{eq:scalarproblem} in Section~\ref{sec:numerics} to compute boundaries numerically.

\section{The Rate Deficit of Semi-Unitary Signalling}\label{sec:deficit}

Semi-unitary signalling with received covariance $\bA=\bH\bR\bH^{\herm}$ cannot exceed the Gaussian rate. Its deficit per block is
\begin{equation}\label{eq:kT}
\kT(\bA)=T\log\det(\bI+\bA)-\IT(\bA)\ \ge0 .
\end{equation}
This section determines $\kT$ for large $T$ at every SNR, and for large SNR at every $T$.

\subsection{Moments of the Gram Matrix}

For $\bA\in\Hp{N}$ and $\bB=\bI+\bA$ define the linear maps on $\Hm{N}$
\begin{equation}\label{eq:VB}
\cV_{\bA}\colon\bDelta\mapsto\bDelta+\bA\bDelta+\bDelta\bA,\qquad \cB_{\bA}\colon\bDelta\mapsto\bB\bDelta\bB,
\end{equation}
and let $\cH\colon\Hm{M}\to\Hm{N}$, $\cH\bW=\bH\bW\bH^{\herm}$, with adjoint $\cH^*\bDelta=\bH^{\herm}\bDelta\bH$. Both maps in \eqref{eq:VB} are self-adjoint and positive definite; in an eigenbasis of $\bA$ with eigenvalues $a_1,\dots,a_N$ they multiply the $(i,j)$ entry by $1+a_i+a_j$ and by $(1+a_i)(1+a_j)$.

\begin{lemma}[Exact first and second moments]\label{lem:moments}
For any input law with $\E\|\tR\|^2<\infty$, with $\mR=\E\tR$, $\mA=\bH\mR\bH^{\herm}$ and $\mathcal{C}_R$ the covariance operator of $\tR$,
\begin{align}
\E[\bS\mid\bX]&=T(\bI+\bH\tR\bH^{\herm}),\\
\Cov(\bS\mid\bX)&=T\,\cV_{\bH\tR\bH^{\herm}},\\
\Cov(\bS)&=T\,\cV_{\mA}+T^2\,\cH\,\mathcal{C}_R\,\cH^*,\label{eq:covS}\\
\Cov(\tR,\bS)&=T\,\mathcal{C}_R\,\cH^* .
\end{align}
\end{lemma}

Under Gaussian signalling with covariance $\bR$ the Gram matrix is central Wishart with covariance operator $T\cB_{\bA}$; under semi-unitary signalling it is $T\cV_{\bA}$. The two differ by $T$ times the map $\bDelta\mapsto\bA\bDelta\bA$, which is exactly the contribution $T^2\cH\mathcal{C}_R\cH^*$ of a Wishart sample covariance in \eqref{eq:covS}.

\subsection{Large Coherence Length}

\begin{theorem}[Semi-unitary deficit]\label{thm:kappa}
For every compact $\mathsf{K}\subset\Hp{N}$,
\begin{equation}
\lim_{T\to\infty}\ \sup_{\bA\in\mathsf{K}}\bigl|\kT(\bA)-\kappa(\bA)\bigr|=0,
\end{equation}
where, with $a_1,\dots,a_N$ the eigenvalues of $\bA$,
\begin{align}
\kappa(\bA)&=\KL\bigl(\cV_{\bA}\,\|\,\cB_{\bA}\bigr)=\frac12\sum_{i,j=1}^{N}\phi(\tau_{ij}),\label{eq:kappa}\\
\tau_{ij}&=\frac{1+a_i+a_j}{(1+a_i)(1+a_j)}.\label{eq:tau0}
\end{align}
\end{theorem}

In words: per block, semi-unitary signalling loses the Kullback--Leibler divergence between the Gaussian limits of the output Gram matrix under semi-unitary and under Gaussian signalling. The proof (Appendix~\ref{app:deficit}) writes $\kT$ through \eqref{eq:IT} and needs two facts with uniformity in $\bA$: the entropy of the noncentral Wishart matrix $\bS_{\bA}$ approaches that of the Gaussian with the same covariance, and $\E\log\det\bS_{\bA}$ has a second-order expansion. Uniformity matters because in Section~\ref{sec:second} the matrix $\bA$ is itself random.

\begin{corollary}[Limiting regimes]\label{cor:kappalimits}
Let $\bA$ have rank $r$ and nonzero eigenvalues $a_1,\dots,a_r$.
\begin{enumerate}
\item[(i)] As $\min_i a_i\to\infty$,
\begin{equation}\label{eq:kappahigh}
\kappa(\bA)=\frac12\sum_{i,j=1}^{r}\Bigl[\log\frac{a_ia_j}{a_i+a_j}-1\Bigr]+o(1).
\end{equation}
In particular $\kappa(\rho\bA)=\frac{r^2}{2}\log\rho+O(1)$ as $\rho\to\infty$.
\item[(ii)] As $\bA\to0$, $\kappa(\bA)=\frac14(\tr\bA^2)^2\,(1+o(1))$.
\end{enumerate}
\end{corollary}

Part (i) recovers the loss of $r^2/(2T)$ degrees of freedom per channel use of semi-unitary signalling at high SNR \cite{xiong2023}, which reflects the real dimension $2rT-r^2$ of $\St(r,T)$, and supplies the constant. Part (ii) shows that at low SNR the deficit is of fourth order in the SNR: the two schemes are then nearly equivalent. For $N=1$, \eqref{eq:kappa} reads $\kappa(a)=\frac12\phi\bigl((1+2a)/(1+a)^2\bigr)$; this is the limiting divergence between the output law induced by a uniform input on a sphere and the capacity-achieving output law, a quantity whose boundedness is a known tool in the finite-blocklength analysis of Gaussian channels with inputs on the power shell \cite{ppv2010,molavian2015}.

\subsection{High SNR at Fixed Coherence Length}\label{sec:highsnr}

\begin{proposition}[Fixed-$T$ high-SNR expansion]\label{prop:highsnr}
Let $\bA\in\Hp{N}$ have rank $r\le T$ and nonzero eigenvalues $a_i=\rho\alpha_i$, $i=1,\dots,r$, with fixed $\alpha_i>0$. As $\rho\to\infty$ with $T$ fixed,
\begin{multline}\label{eq:highsnr}
\IT(\bA)=\Bigl(T-\frac r2\Bigr)\sum_{i=1}^{r}\log a_i+\sum_{i<j}\log\frac{a_i+a_j}{\sqrt{a_ia_j}}\\
+r\Bigl(T-\frac r2\Bigr)\log\frac Te-\sum_{i=1}^{r}\log\Gamma(T-i+1)+r\log(2\sqrt\pi)+o(1).
\end{multline}
\end{proposition}

The proof (Appendix~\ref{app:highsnr}) starts from the exact formula \eqref{eq:exactsu} and uses the large-argument behaviour of the Bessel functions in \eqref{eq:F01det} together with a second-order expansion of a nuclear norm. The same expression follows from a volume computation of the kind used for noncoherent channels in \cite{zheng2002} and, for sensing-optimal waveforms, in \cite{du2026} (see Remark~\ref{rem:xiong} for the constant): at high SNR, $\IT(\bA)$ is the logarithm of the volume of the image of $\St(r,T)$ under $\bQ\mapsto(T\bA)^{1/2}\bQ$, measured in the Euclidean metric of $\C^{r\times T}$, minus $(rT-r^2/2)\log(\pi e)$. Letting $T\to\infty$ in \eqref{eq:highsnr} and using Stirling's formula reproduces \eqref{eq:kappahigh} including its constant, so the limits $\rho\to\infty$ and $T\to\infty$ commute to this order.

\begin{remark}[Relation to {\cite[Th.~1]{xiong2023}} and to \cite{du2026}]\label{rem:xiong}
For $r=1$, \eqref{eq:highsnr} coincides with the high-SNR rate at the sensing-optimal point given in \cite[Th.~1]{xiong2023}. In the present normalisation that theorem gives, per block,
\begin{multline}\label{eq:xiongF}
\Bigl(T-\frac r2\Bigr)\sum_{i=1}^{r}\log a_i\\
+r\Bigl[\Bigl(T-\frac r2\Bigr)\log\frac Te-\log\Gamma(T)+\log(2\sqrt\pi)\Bigr],
\end{multline}
so that for $r\ge2$ the right-hand side of \eqref{eq:highsnr} exceeds \eqref{eq:xiongF} by
\begin{multline}\label{eq:xiongdiff}
\sum_{i=1}^{r}\log\frac{\Gamma(T)}{\Gamma(T-i+1)}+\frac{r(r-1)}{2}\log2\\
+\sum_{i<j}\log\frac{a_i+a_j}{2\sqrt{a_ia_j}}\ >\ 0 .
\end{multline}
Reading \cite[App.~G--H]{xiong2023}, the three terms appear to have the following origins. First, $\Gamma(T-i+1)$ is replaced by $\Gamma(T)$ in the last step. Second, the volume of the Stiefel manifold used there is the product $\prod_{k=T-r+1}^{T}2\pi^k/(k-1)!$ of areas of unit spheres, whereas the volume induced by the Euclidean metric of $\C^{r\times T}$, which is the one that matters for white Gaussian noise, is larger by the factor $2^{r(r-1)/2}$. Third, the Jacobian of the rescaling $\bQ\mapsto(T\bA)^{1/2}\bQ$ equals $(\det T\bA)^{T-r/2}$ only when all $a_i$ are equal. The pre-log factor is not affected.

A limit of the same form as \eqref{eq:highsnr} was obtained earlier by Du \emph{et al.}\ \cite[App.~D]{du2026} for inputs that are uniform on a generalised Stiefel manifold, by a volume argument with explicit control of the curvature of the manifold. In the present notation their limit contains the factors $\Gamma(T-i+1)$ and the pairs $a_i+a_j$, so that the first and the third term of \eqref{eq:xiongdiff} do not arise, and it equals the right-hand side of \eqref{eq:highsnr} minus $\frac{r(r-1)}{2}\log2$. In our reading this remaining difference is the second term of \eqref{eq:xiongdiff}: the Jacobian is computed there in the Euclidean metric, whereas the volume of the Stiefel manifold is taken from \cite{zheng2002} as the product of sphere areas. For $r=1$ the three expressions coincide.

Table~\ref{tab:highsnr} compares \eqref{eq:highsnr} and \eqref{eq:xiongF} with the exact value from Proposition~\ref{prop:exactsu}, evaluated by Monte Carlo; the exact values lie within $0.015$ nats per block of \eqref{eq:highsnr}, a distance explained by the Monte Carlo error and the $o(1)$ term. They are far from \eqref{eq:xiongF} when $r\ge2$, and they also exclude the constant of \cite{du2026}, which is lower than ours by $0.69$, $2.08$ and $4.16$ nats per block for $r=2,3,4$. For $r=4$ and $T=16$ the difference \eqref{eq:xiongdiff} is at least $20.1$ nats per block, that is, $1.8$ bits per channel use. Expression \eqref{eq:xiongF} is also used in \cite{liu2023isit,xiong2024torch,wwc2026,mohajer2025}. We suggest that both points be checked independently.
\end{remark}

\section{Second-Order Characterization}\label{sec:second}

\subsection{Setting and Main Theorem}

Fix a sensing price $\nu>0$. The covariance-level problem \eqref{eq:lstar} is a concave maximisation; we need its solution to be regular in the following sense.

\begin{assumption}\label{ass:reg}
The function $\ell_\nu$ has a unique maximiser $\Rnu$ over $\{\bR\in\Hp{M}:\tr\bR\le P\}$; $\Rnu$ is positive definite; and $c$ is three times continuously differentiable in a neighbourhood of $\Rnu$ with a positive definite Hessian $\nabla^2c(\Rnu)$ (as a quadratic form on $\Hm{M}$).
\end{assumption}

The asymptotic statements below are uniform over sets of prices and costs on which this assumption holds with common constants. Uniformity is needed for two reasons: boundary points are obtained from a range of prices, and in Example~\ref{ex:tr} the cost, and with it the prices of interest, depend on $T$. Only the product $\nu c$ enters the problem.

\begin{definition}[Regular family]\label{def:regular}
A set $\mathcal{K}$ of pairs $(\nu,c)$, with $\nu>0$ and $c$ as in Assumption~\ref{ass:c}, is a \emph{regular family} if there are constants $r_0>0$, $\mu>0$ and $K<\infty$ such that, for every $(\nu,c)\in\mathcal{K}$,
\begin{enumerate}
\item[(i)] $\ell_\nu$ has a unique maximiser $\Rnu$ over $\{\bR\in\Hp{M}:\tr\bR\le P\}$, and $\Rnu\succeq r_0\bI$;
\item[(ii)] on the ball $\{\bR:\|\bR-\Rnu\|\le r_0/2\}$ (Frobenius norm) the function $\nu c$ is three times continuously differentiable, with second and third derivatives bounded in norm by $K$;
\item[(iii)] $\nu\,\nabla^2c(\Rnu)[\bW,\bW]\ge\mu\|\bW\|^2$ for all $\bW\in\Hm{M}$.
\end{enumerate}
\end{definition}

For a single pair this is Assumption~\ref{ass:reg}. The quantities $\ell^\star(\nu)$, $\Rnu$, $V_T(\nu)$ and those defined next depend on the pair $(\nu,c)$; we keep the notation, which shows the price only. Two kinds of regular families are used (Lemma~\ref{lem:regular} in Appendix~\ref{app:second}): the pairs $(\nu,c)$ with a fixed cost $c$ and $\nu$ in a compact set of prices at each of which Assumption~\ref{ass:reg} holds; and, in Example~\ref{ex:tr}, the pairs for which $\nu\kappa_{\mathrm s}$ lies in a compact subset of $(0,\infty)$ and $\delta$ is small enough, which covers the dependence of \eqref{eq:ctr} on $T$.

Write $\mA_\nu=\bH\Rnu\bH^{\herm}$. A zero-mean fluctuation $T^{-1/2}\bW$ of the sample covariance around a positive definite $\bR$, with covariance operator $\bm\Sigma$ of $\bW$, has two effects to order $1/T$. At the sensing receiver it raises the cost by $\frac{1}{2T}\langle\nabla^2c(\bR),\bm\Sigma\rangle$, where $\langle\nabla^2c(\bR),\bm\Sigma\rangle=\E\,\nabla^2c(\bR)[\bW,\bW]$. At the communication receiver it changes the covariance operator of the Gram matrix from $T\cV_{\bA}$ to $T(\cV_{\bA}+\cH\bm\Sigma\cH^*)$, $\bA=\bH\bR\bH^{\herm}$, by Lemma~\ref{lem:moments}. Define
\begin{align}
D_{\bR}(\bm\Sigma)&=\KL\bigl(\cV_{\bA}+\cH\bm\Sigma\cH^*\,\big\|\,\cB_{\bA}\bigr),\label{eq:DSigma}\\
\Gamma(\nu)&=\min_{\bm\Sigma\succeq0}\Bigl\{D_{\Rnu}(\bm\Sigma)+\frac{\nu}{2}\bigl\langle\nabla^2c(\Rnu),\bm\Sigma\bigr\rangle\Bigr\},\label{eq:Gamma}
\end{align}
where the minimum is over positive semidefinite self-adjoint operators on $\Hm{M}$. The objective in \eqref{eq:Gamma} is convex in $\bm\Sigma$ and, under Assumption~\ref{ass:reg}, coercive, so the minimum is attained; let $\bm\Sigma_\nu$ be a minimiser. Note that $D_{\bR}(0)=\kappa(\bA)$ and that $D_{\bR}(\bm\Sigma)=0$ for the Wishart covariance $\bm\Sigma\colon\bW\mapsto\bR\bW\bR$.

\begin{theorem}[Second-order characterization]\label{thm:second}
Let $\mathcal{K}$ be a regular family. Then, as $T\to\infty$,
\begin{equation}\label{eq:second}
V_T(\nu)=\ell^\star(\nu)-\frac{\Gamma(\nu)}{T}+o\Bigl(\frac1T\Bigr)
\end{equation}
uniformly over $(\nu,c)\in\mathcal{K}$; that is, $\sup_{\mathcal{K}}\bigl|T(\ell^\star(\nu)-V_T(\nu))-\Gamma(\nu)\bigr|\to0$, each quantity being evaluated for the pair in question. In particular, \eqref{eq:second} holds along every sequence of pairs $(\nu_T,c_T)\in\mathcal{K}$ and, for a fixed cost, uniformly on every compact set of prices at each of which Assumption~\ref{ass:reg} holds. The expansion is attained by the inputs $\bX=(T\tR)^{1/2}\bQ$ with $\bQ$ uniform on $\St(M,T)$ and
\begin{equation}\label{eq:dither}
\tR=\Rnu+T^{-1/2}\,\bW,
\end{equation}
where $\bW$ is independent of $\bQ$ and Gaussian $\cN(0,\bm\Sigma_\nu)$ conditioned on $\|\bW\|\le T^{1/10}$.
\end{theorem}

The theorem has a converse part, valid for every input law, and an achievability part. Both are proved in Appendix~\ref{app:second}. The construction \eqref{eq:dither} is a \emph{covariance dither}: the transmitter draws, once per block, a sample covariance from a narrow cloud around the covariance-level optimum and then sends a uniformly distributed block with that sample covariance. The receiver reads the dither off the Gram matrix of its observation; this is the term $I(\tR;\bS)$ in \eqref{eq:decomp}.

The achievability argument does not use the optimality of $\Rnu$ or of $\bm\Sigma_\nu$, and we record it separately.

\begin{proposition}[Covariance dithering]\label{prop:dither}
Let $\bR\in\Hp{M}$ be positive definite with $\tr\bR\le P$, let $c$ be three times continuously differentiable near $\bR$, and let $\bm\Sigma\succeq0$. The inputs \eqref{eq:dither} with $(\Rnu,\bm\Sigma_\nu)$ replaced by $(\bR,\bm\Sigma)$ satisfy $\E\tr\tR=\tr\bR$ and
\begin{align}
\E\,c(\tR)&=c(\bR)+\frac{1}{2T}\bigl\langle\nabla^2c(\bR),\bm\Sigma\bigr\rangle+o\Bigl(\frac1T\Bigr),\label{eq:dithercost}\\
\frac1T I(\bX;\bY)&\ge C(\bR)-\frac{D_{\bR}(\bm\Sigma)}{T}-o\Bigl(\frac1T\Bigr).\label{eq:ditherrate}
\end{align}
For any constants $r_0>0$ and $\bar s,K<\infty$, the remainders are uniform over all $\bR\succeq r_0\bI$ with $\tr\bR\le P$, all $\bm\Sigma\succeq0$ with $\Tr\bm\Sigma\le\bar s$ and all costs whose second and third derivatives are bounded in norm by $K$ on the ball $\{\bR':\|\bR'-\bR\|\le r_0/2\}$.
\end{proposition}

\subsection{Reading the Result}

\emph{The price of sensing is a divergence.} By \eqref{eq:DSigma}, $D_{\bR}(\bm\Sigma)$ is the divergence between the Gaussian limit of the Gram matrix under the dithered input and under the capacity-achieving Gaussian input. Sensing wants $\bm\Sigma=0$; communication wants the Wishart covariance; $\Gamma(\nu)$ is the best compromise at price $\nu$. It always lies between $0$ and the semi-unitary value $\kappa(\mA_\nu)$, which it reaches once $\nu$ is so large that no dither is worth its sensing cost (Section~\ref{sec:closed}).

\emph{Three terms.} The proof shows where the divergence comes from. With $\bA=\bH\bR\bH^{\herm}$,
\begin{align}\label{eq:threeterms}
-D_{\bR}(\bm\Sigma)={}&\underbrace{\tfrac12\log\det\bigl(\mathcal{I}+\cV_{\bA}^{-1}\cH\bm\Sigma\cH^*\bigr)}_{\text{information in the dither}}\notag\\
&-\underbrace{\tfrac12\Tr\bigl(\cB_{\bA}^{-1}\cH\bm\Sigma\cH^*\bigr)}_{\text{concavity loss of }C}\;-\underbrace{\kappa(\bA)}_{\text{semi-unitary deficit}} .
\end{align}
The first term is $I(\tR;\bS)$ for a Gaussian dither observed in Gaussian noise of covariance $\cV_{\bA}$; the second is the limit of $T\,\E[C(\bR)-C(\tR)]$, a loss due to the concavity of $C$; the third is Theorem~\ref{thm:kappa}. The rate lost to dithering is logarithmic in the dither variance, whereas the sensing penalty is linear in it. A small dither therefore recovers much of the semi-unitary deficit at little sensing cost, which is why time sharing is far from optimal near the sensing-optimal point.

\emph{Two moments are prescribed.} The construction \eqref{eq:dither} fixes the mean $\Rnu$ and the covariance $T^{-1}\bm\Sigma_\nu$ of the sample covariance; the Gaussian shape of the dither is used only through its entropy, which makes the linear-estimation bound on $I(\tR;\bS)$ tight to this order. The theorem does not say that every second-order optimal input has these two moments, nor that the optimal law is Gaussian at finite $T$. It is compatible with the discreteness of the exactly optimal law for one transmit antenna \cite{wwc2026b}: nothing in the argument prevents a discrete law whose atoms are dense on the scale $T^{-1/2}$ from attaining the same expansion, although we do not prove that one does.

\subsection{The Boundary}

Lagrangian duality turns Theorem~\ref{thm:second} into statements about $R_T(\eps)$. For the outer bound, $R_{\mathrm{out}}(\eps)=\min_{\nu\ge0}\{\ell^\star(\nu)+\nu\eps\}$ whenever $\eps$ exceeds the smallest value of $c$ under the power constraint.

\begin{corollary}[Boundary]\label{cor:boundary}
\begin{enumerate}
\item[(i)] \emph{Parametric form.} Let $\mathcal{K}$ be a regular family and let $\eps_T(\nu)$ be the sensing cost of the input \eqref{eq:dither}. Uniformly over $(\nu,c)\in\mathcal{K}$,
\begin{align}
\nu\eps_T(\nu)&=\nu c(\Rnu)+\tfrac{\nu}{2T}\langle\nabla^2c(\Rnu),\bm\Sigma_\nu\rangle+o(T^{-1}),\label{eq:paramcost}\\
R_T(\eps_T(\nu))&=C(\Rnu)-\tfrac1T D_{\Rnu}(\bm\Sigma_\nu)+o(T^{-1}).\label{eq:paramrate}
\end{align}
\item[(ii)] \emph{Smooth points.} Let the cost be fixed, let $\eps$ be such that $\nu_\eps>0$ is the unique minimiser of $\nu\mapsto\ell^\star(\nu)+\nu\eps$ (equivalently, $R_{\mathrm{out}}$ is differentiable at $\eps$ with derivative $\nu_\eps$), and let Assumption~\ref{ass:reg} hold for all $\nu$ in a neighbourhood of $\nu_\eps$. Then
\begin{equation}\label{eq:boundary}
R_T(\eps)=R_{\mathrm{out}}(\eps)-\frac{\Gamma(\nu_\eps)}{T}+o\Bigl(\frac1T\Bigr).
\end{equation}
\end{enumerate}
\end{corollary}

Part (i) says that the dithered input at price $\nu$ lies on the boundary up to $o(1/T)$: no input with the same sensing cost has a rate that is larger by more than $o(1/T)$. It needs no condition on the outer bound and, being uniform, applies to costs that depend on $T$. The pairs in (i) without their remainders,
\begin{equation}\label{eq:curve}
\begin{aligned}
\eps&=c(\Rnu)+\tfrac{1}{2T}\bigl\langle\nabla^2c(\Rnu),\bm\Sigma_\nu\bigr\rangle,\\
R&=C(\Rnu)-\tfrac1T\,D_{\Rnu}(\bm\Sigma_\nu),
\end{aligned}
\qquad\nu>0,
\end{equation}
form a curve which we call the second-order law. In part (ii), moving along the outer bound by the cost excess of the dithered input converts it, at exchange rate $\nu$, into the single rate loss $\Gamma(\nu)/T$ of \eqref{eq:boundary}.

In symmetric situations the outer bound has a single Pareto-optimal point: one covariance $\bR_\star$ maximises $C$ and minimises $c$ at the same time. Then every $\nu>0$ is a multiplier at that point, part (ii) does not apply, and the whole tradeoff takes place in a $1/T$-neighbourhood of the corner.

\begin{corollary}[Boundary at a corner of the outer bound]\label{cor:corner}
Suppose that Assumption~\ref{ass:reg} holds for every $\nu>0$ with the same maximiser $\Rnu=\bR_\star$. Then for every $e>0$,
\begin{equation}\label{eq:corner}
R_T\Bigl(c(\bR_\star)+\frac eT\Bigr)=C(\bR_\star)-\frac{\widetilde\Gamma(e)}{T}+o\Bigl(\frac1T\Bigr),
\end{equation}
where
\begin{equation}\label{eq:Gammatilde}
\widetilde\Gamma(e)=\min\Bigl\{D_{\bR_\star}(\bm\Sigma):\ \bm\Sigma\succeq0,\ \tfrac12\bigl\langle\nabla^2c(\bR_\star),\bm\Sigma\bigr\rangle\le e\Bigr\}.
\end{equation}
More generally, let $\mathcal{C}$ be a set of costs such that, for every compact $\mathsf{N}\subset(0,\infty)$, the pairs $(\nu,c)$ with $\nu\in\mathsf{N}$ and $c\in\mathcal{C}$ form a regular family, all with the same maximiser $\bR_\star$. Then \eqref{eq:corner} holds uniformly over $c\in\mathcal{C}$ and over $e$ in compact subsets of $(0,\infty)$, with $\widetilde\Gamma$ computed for the cost in question.
\end{corollary}

The function $\widetilde\Gamma$ is convex and nonincreasing, equals $\kappa(\bH\bR_\star\bH^{\herm})$ at $e=0$ and vanishes for $e\ge e_{\mathrm G}=\frac12\langle\nabla^2c(\bR_\star),\bm\Sigma_{\mathrm W}\rangle$, the second-order cost excess of Gaussian signalling ($\bm\Sigma_{\mathrm W}\colon\bW\mapsto\bR_\star\bW\bR_\star$).

\begin{remark}[Scope]\label{rem:scope}
(a) The Hessian condition in Assumption~\ref{ass:reg} excludes cost functions with flat directions at $\Rnu$, for instance a CRB that depends on the covariance only through a few linear functionals. The converse proof uses it to confine near-optimal input laws to a neighbourhood of $\Rnu$ of radius $T^{-2/5}$. (b) Positive definiteness of $\Rnu$ is used in the converse, where it makes $\Rnu$ a stationary point, and in the construction \eqref{eq:dither}. In Example~\ref{ex:tr} it holds, for instance, when $\nu\kappa_{\mathrm s}/\delta^2$ exceeds the multiplier of the power constraint, since then every eigen-direction receives power. (c) At $\nu=0$ the region ends in the communication-optimal point, which is attained exactly by Gaussian signalling \cite{xiong2023}; \eqref{eq:second} is consistent with it since, in Example~\ref{ex:tr}, $\Gamma(\nu)\to0$ as $\nu\to0$. (d) In \eqref{eq:ctr} the cost depends on $T$ through $\kappa_{\mathrm s}$ and $\delta$, both proportional to $1/T$. The factor $\kappa_{\mathrm s}$ only sets the unit of the CRB axis: $\nu c(\bR)=\tilde\nu\tr(\bR+\delta\bI)^{-1}$ with $\tilde\nu=\nu\kappa_{\mathrm s}$, and the prices of interest are those with $\tilde\nu$ of order one, that is, $\nu$ of order $T$. By Lemma~\ref{lem:regular}(b) the pairs with $\tilde\nu$ in a compact subset of $(0,\infty)$ and $0<\delta\le\delta_0$ form a regular family when $\delta_0$ is small enough, and $\delta=\sigma_{\mathrm s}^2/(\sigma_{\mathrm p}^2T)$ is eventually below any such $\delta_0$. Theorem~\ref{thm:second}, Proposition~\ref{prop:dither} and Corollary~\ref{cor:boundary}(i) therefore hold with $\ell^\star$, $\Rnu$, $\bm\Sigma_\nu$ and $\Gamma$ computed for the cost at the given $T$; for an isotropic channel, where all prices share one maximiser, Corollary~\ref{cor:corner} applies in its uniform form (Corollary~\ref{cor:iso}). This is how the results are used in Sections~\ref{sec:closed} and~\ref{sec:numerics}.
\end{remark}

\section{Closed Forms for Target-Response Estimation}\label{sec:closed}

This section specialises the theory to Example~\ref{ex:tr}, $c(\bR)=\kappa_{\mathrm s}\tr(\bR+\delta\bI)^{-1}$. Let $\bH^{\herm}\bH=\bV\diag(g_1,\dots,g_M)\bV^{\herm}$ with $g_1\ge\dots\ge g_M\ge0$. Proofs are in Appendix~\ref{app:closed}. Both $\kappa_{\mathrm s}$ and $\delta$ are proportional to $1/T$. By Remark~\ref{rem:scope}(d) the results of Section~\ref{sec:second} apply with the price measured by $\nu\kappa_{\mathrm s}$ and with $\Rnu$, $\bm\Sigma_\nu$ and $\Gamma(\nu)$ evaluated for the value of $\delta$ at the given $T$; the formulas below are to be read in this way.

\subsection{Mode Water-Filling}

For $\nu>0$ the covariance-level optimum is unique and diagonal in the eigenbasis of the channel: $\Rnu=\bV\diag(p_1,\dots,p_M)\bV^{\herm}$, where $p$ maximises $\sum_k[\log(1+g_kp_k)-\nu\kappa_{\mathrm s}/(p_k+\delta)]$ under $\sum_kp_k\le P$, $p_k\ge0$. Assumption~\ref{ass:reg} holds if and only if all $p_k$ are positive. Put $a_k=g_kp_k$, $b_k=p_k+\delta$ and
\begin{equation}\label{eq:modeparams}
\begin{aligned}
\tau^0_{kl}&=\frac{1+a_k+a_l}{(1+a_k)(1+a_l)},\qquad \eta_{kl}=\frac{b_k+b_l}{b_k^2b_l^2},\\
\gamma_{kl}&=\frac{g_kg_l}{(1+a_k)(1+a_l)}.
\end{aligned}
\end{equation}
Write a fluctuation as $\bW=\bV\bm\Theta\bV^{\herm}$ and use the orthonormal coordinates $\Theta_{kk}$, $\sqrt2\,\mathrm{Re}\,\Theta_{kl}$, $\sqrt2\,\mathrm{Im}\,\Theta_{kl}$ ($k<l$) of $\bm\Theta\in\Hm{M}$. We call the index pair $(k,l)$ a \emph{mode}; a covariance operator is mode-diagonal with variances $\sigma^2_{kl}=\sigma^2_{lk}$ if these coordinates are uncorrelated, $\Theta_{kk}$ has variance $\sigma^2_{kk}$ and both coordinates of the pair $k<l$ have variance $\sigma^2_{kl}$. Under Gaussian signalling the sample covariance has mode variances $p_kp_l$ (times $1/T$), which we call the Wishart level.

\begin{proposition}[Mode water-filling]\label{prop:wf}
Let all $p_k$ be positive. A minimiser $\bm\Sigma_\nu$ of \eqref{eq:Gamma} is mode-diagonal with
\begin{equation}\label{eq:wf}
\tau_{kl}=\max\Bigl\{\tau^0_{kl},\ \frac{\gamma_{kl}}{\gamma_{kl}+\nu\kappa_{\mathrm s}\eta_{kl}}\Bigr\},\qquad \sigma^2_{kl}=\frac{\tau_{kl}-\tau^0_{kl}}{\gamma_{kl}}
\end{equation}
(and $\sigma^2_{kl}=0$ if $g_kg_l=0$), and
\begin{equation}\label{eq:Gammawf}
\Gamma(\nu)=\sum_{k,l=1}^{M}\Bigl[\frac12\phi(\tau_{kl})+\frac{\nu\kappa_{\mathrm s}}{2}\,\eta_{kl}\,\sigma^2_{kl}\Bigr].
\end{equation}
The first sum is $D_{\Rnu}(\bm\Sigma_\nu)$ and the second is $\nu$ times the cost excess $\frac12\langle\nabla^2c(\Rnu),\bm\Sigma_\nu\rangle$. Each mode keeps the share
\begin{equation}\label{eq:share}
s_{kl}=\frac{\sigma^2_{kl}}{p_kp_l}=\frac{\tau_{kl}-\tau^0_{kl}}{1-\tau^0_{kl}}\in[0,1)
\end{equation}
of its Wishart variance.
\end{proposition}

\emph{Freezing.} By \eqref{eq:wf}, mode $(k,l)$ carries no dither if and only if
\begin{equation}\label{eq:freeze}
\nu\kappa_{\mathrm s}\,\eta_{kl}\ \ge\ \frac{g_kg_l\,a_ka_l}{(1+a_k)(1+a_l)(1+a_k+a_l)} .
\end{equation}
The right-hand side is small for modes that involve a weak eigen-direction of the channel, so these freeze first as the price rises (Fig.~\ref{fig:modes}). Once \eqref{eq:freeze} holds for all modes, $\bm\Sigma_\nu=0$, $\Gamma(\nu)=\kappa(\mA_\nu)$, and semi-unitary signalling is second-order optimal; below that price it is not. Gaussian signalling, $s_{kl}=1$, is second-order optimal for no positive price. For $M=N=1$, \eqref{eq:freeze} reads $\nu c''(p)\ge g^2a^2/((1+a)^2(1+2a))$. For this case the exact price beyond which a single mass point is optimal at finite $T$ is given in \cite{wwc2026b}; \eqref{eq:freeze} is its second-order counterpart, and it extends the single-threshold picture to one threshold per mode.

\subsection{Isotropic Channels and High SNR}

\begin{corollary}[Isotropic channel]\label{cor:iso}
Let $\bH^{\herm}\bH=g\bI_M$ and put $p=P/M$, $a=gp$, $b=p+\delta$, $\tau^0=(1+2a)/(1+a)^2$ and $\eps_{\min}=\kappa_{\mathrm s}M/b$. For every $u>0$,
\begin{multline}\label{eq:iso}
R_T\Bigl(\eps_{\min}\Bigl(1+\frac uT\Bigr)\Bigr)=M\log(1+a)\\
-\frac{M^2}{2T}\,\phi\Bigl(\tau^0+(1-\tau^0)\min\Bigl\{1,\frac{u}{M}\frac{b^2}{p^2}\Bigr\}\Bigr)+o\Bigl(\frac1T\Bigr).
\end{multline}
Here $\kappa_{\mathrm s}$ and $\delta$ may depend on $T$, as they do in \eqref{eq:ctr}; the remainder is uniform over $\kappa_{\mathrm s}>0$, over $\delta$ in bounded subsets of $(0,\infty)$ and over $u$ in compact subsets of $(0,\infty)$.
\end{corollary}

Here $\bR_\star=p\bI$ is the single Pareto-optimal point of the outer bound, so Corollary~\ref{cor:corner} applies, in its uniform form because $\delta$ depends on $T$. The curve \eqref{eq:iso} starts at the semi-unitary deficit $\frac{M^2}{2}\phi(\tau^0)=\kappa(a\bI)$ for $u=0$ and reaches zero at $u=Mp^2/b^2\approx M$, the relative CRB excess of Gaussian signalling times $T$.

\emph{High SNR.} Let $\bH$ have rank $M$ and let all channel gains $g_k$ grow at a fixed price $\nu$. Then $\tau^0_{kl}\to0$ and $\gamma_{kl}\,p_kp_l\to1$, and \eqref{eq:wf}--\eqref{eq:Gammawf} give
\begin{equation}\label{eq:Gammahigh}
\Gamma(\nu)=\frac12\sum_{k,l=1}^{M}\log\bigl(1+\nu\kappa_{\mathrm s}\,\eta_{kl}\,p_kp_l\bigr)+o(1),
\end{equation}
which stays bounded, whereas $\kappa(\mA_\nu)$ grows like $\frac{M^2}{2}\log\mathrm{SNR}$. In the form \eqref{eq:iso}, and for $\delta\ll p$ so that $b\approx p$: as the SNR grows, the second-order term for a relative CRB excess $x\le M/T$ tends to $\frac{M^2}{2T}\bigl[\log\frac{M}{Tx}-1+\frac{Tx}{M}\bigr]$ nats per channel use, a bounded quantity. The order of the limits matters: $T\to\infty$ is taken first, and the remainders $o(1/T)$ of Section~\ref{sec:second} are not claimed to be uniform in the SNR. With this proviso, the loss of $M^2/(2T)$ degrees of freedom of semi-unitary signalling \cite{xiong2023} appears as a feature of the extreme point of the region: the second-order term shows no such loss at any fixed sensing slack $Tx>0$.

\subsection{Two Finite-$T$ Schemes}

Proposition~\ref{prop:dither} is asymptotic. For numerical work at moderate $T$ we need inputs whose sample covariance is positive semidefinite by construction and whose rate can be bounded rigorously. Both schemes below are of the form $\bX=(T\tR)^{1/2}\bQ$ with $\tR=\bV[\diag(p)+T^{-1/2}\bm\Theta]\bV^{\herm}$, a mode-diagonal fluctuation $\bm\Theta$ with variances $\sigma^2_{kl}$, and $\E\tR=\Rnu$. Let
\begin{equation}\label{eq:fsigma}
f(\sigma^2)=\frac12\sum_{k,l=1}^{M}\log\Bigl(1+\frac{g_kg_l\,\sigma^2_{kl}}{1+a_k+a_l}\Bigr).
\end{equation}

\begin{proposition}[Finite-$T$ rate bounds]\label{prop:finite}
Let $T\ge\max(M,N)$. For the two schemes defined below,
\begin{equation}\label{eq:finitebound}
I(\bX;\bY)\ \ge\ \bigl[f(\sigma^2)-\Delta\bigr]^+ +\E\bigl[T\,C(\tR)-\kT(\bH\tR\bH^{\herm})\bigr],
\end{equation}
with the following $\sigma^2$ and $\Delta$.
\begin{enumerate}
\item[(a)] \emph{Gaussian dither.} $\bm\Theta$ is Gaussian with mode variances $\sigma^2_{kl}$, conditioned on the event $\mathsf{G}=\{\diag(p)\pm T^{-1/2}\bm\Theta\succ0\}$. Let $\pi=\Pr(\mathsf{G}^{\mathrm c})$ for the unconditioned $\bm\Theta$ and let $\chi$ be the sum, over its coordinates with positive variance, of their squares divided by their variances. Then
\begin{equation}
\Delta=-\log(1-\pi)+\frac{\E[\chi;\mathsf{G}^{\mathrm c}]}{2(1-\pi)} .
\end{equation}
\item[(b)] \emph{Schur-shrunk Wishart.} For $w\in[0,1]^M$ with $m$ nonzero entries, $T\ge m$,
\begin{equation}\label{eq:sw}
\tR=\bV\bigl[\diag(p\,(1-w))+\bD_w\,\mathbf{W}_T\,\bD_w\bigr]\bV^{\herm},
\end{equation}
where $\bD_w=\diag(\sqrt{p_kw_k})$ and $\mathbf{W}_T=T^{-1}\bG\bG^{\herm}$, $\bG\in\C^{M\times T}$ with independent $\mathcal{CN}(0,1)$ entries. Then $\sigma^2_{kl}=w_kw_lp_kp_l$ and $\Delta=\Delta_{m,T}$, the relative entropy of the $m\times m$ complex Wishart matrix $\mathbf{W}_T$ from the Gaussian law with the same mean and covariance,
\begin{multline}
\Delta_{m,T}=\frac{m^2}{2}\log(2\pi eT)-\frac{m(m-1)}{2}\log(2\pi)-mT\\
+\sum_{i=1}^{m}\bigl[(T-m)\,\psi(T-i+1)-\log\Gamma(T-i+1)\bigr],
\end{multline}
with $\psi$ the digamma function.
\end{enumerate}
\end{proposition}

In \eqref{eq:finitebound} the bracket bounds $I(\tR;\bS)$ from below by linear estimation of the dither from the Gram matrix, and the second term is the exact semi-unitary part of \eqref{eq:decomp}, computable through Proposition~\ref{prop:exactsu}. The Gaussian dither is the construction of Theorem~\ref{thm:second} with a symmetric conditioning that keeps the mean; it is accurate when the dither is small compared with the Wishart level, so that $\pi$ and $\Delta$ are negligible. The matrix \eqref{eq:sw} is positive semidefinite for every realisation and every $w\in[0,1]^M$, equals the Gaussian-signalling sample covariance for $w=\mathbf{1}$ and the deterministic one for $w=0$, and shrinks the Wishart variance of mode $(k,l)$ by the factor $w_kw_l$; it serves at prices where the optimal shares \eqref{eq:share} are large. The product form $w_kw_l$ cannot match \eqref{eq:share} mode by mode; we choose $w$ by minimising the objective of \eqref{eq:Gamma} over product-form variances. The constants $\Delta_{m,T}$ are small: $\Delta_{4,16}=0.758$ and $\Delta_{4,64}=0.180$ nats per block.

\section{Numerical Results}\label{sec:numerics}

All Monte Carlo figures below are given with one standard error in units of the last digit where relevant. Code and stored results for every table and figure accompany the paper; a README file maps each item to the script that produces it.

\subsection{The Semi-Unitary Deficit}

Table~\ref{tab:kappa} compares the exact deficit $\kT(\bA)$ of \eqref{eq:kT}, computed from Proposition~\ref{prop:exactsu} (by quadrature for $N=1$, by Monte Carlo with $6\times10^5$ samples otherwise), with its limit $\kappa(\bA)$ of Theorem~\ref{thm:kappa}. The difference decays like $1/T$ and is below $3\%$ already at $T=16$ in the largest case, whose eigenvalues are of the size met at the sensing end of the $4\times4$ example of Section~\ref{sec:bench} (there $606$, $174$, $96$ and $3.4$ for channel A).

\begin{table}[t]
\caption{Semi-unitary deficit $\kT(\bA)$ in nats per block and its limit $\kappa(\bA)$. Standard errors: none for $N=1$; $0.0013$, $0.0017$ and $0.0033$ for the last three rows.}
\label{tab:kappa}
\centering
\begin{tabular}{@{}lccccc@{}}
\toprule
eigenvalues of $\bA$ & $T=8$ & $16$ & $32$ & $64$ & $\kappa(\bA)$\\
\midrule
$10$ & 0.4671 & 0.4648 & 0.4636 & 0.4630 & 0.4624\\
$100$ & 1.4830 & 1.4782 & 1.4757 & 1.4745 & 1.4733\\
$10,\ 3$ & 1.1145 & 1.0832 & 1.0697 & 1.0630 & 1.0578\\
$100,\ 10$ & 3.4550 & 3.3968 & 3.3666 & 3.3525 & 3.3391\\
$621,\ 178,\ 98,\ 3.1$ & 19.300 & 18.719 & 18.466 & 18.351 & 18.230\\
\bottomrule
\end{tabular}
\end{table}

Table~\ref{tab:highsnr} concerns Proposition~\ref{prop:highsnr} and Remark~\ref{rem:xiong}. The exact semi-unitary information, from \eqref{eq:exactsu} with $6\times10^5$ samples, agrees with \eqref{eq:highsnr} to within $0.015$ nats in all sixteen cases that we ran (SNRs of $30$ to $60$~dB). The differences are within $2.2$ standard errors except in the last row, where the difference of $0.014$ nats is $3.9$ standard errors; they are attributable to the Monte Carlo error and to the neglected $o(1)$ term. Expression \eqref{eq:xiongF} agrees for $r=1$ and is lower by exactly \eqref{eq:xiongdiff} for $r\ge2$. The limit of \cite{du2026} equals \eqref{eq:highsnr} minus $\frac{r(r-1)}{2}\log2$, that is, minus $0.69$, $2.08$ and $4.16$ nats for $r=2,3,4$; the exact values lie hundreds of standard errors above it.

\begin{table}[t]
\caption{Semi-unitary mutual information at high SNR, in nats per block: exact value (Proposition~\ref{prop:exactsu}, standard error in parentheses), expansion \eqref{eq:highsnr} and expression \eqref{eq:xiongF} from \cite{xiong2023}. The limit of \cite{du2026} is the fifth column minus $\frac{r(r-1)}{2}\log2$.}
\label{tab:highsnr}
\centering
\begin{tabular}{@{}cclccc@{}}
\toprule
$r$ & $T$ & eigenvalues & exact & \eqref{eq:highsnr} & \eqref{eq:xiongF}\\
\midrule
1 & 4 & $10^4$ & 33.0633(9) & 33.0620 & 33.0620\\
1 & 8 & $10^5$ & 87.1833(9) & 87.1831 & 87.1831\\
2 & 3 & $10^4,10^4$ & 39.7679(18) & 39.7668 & 38.3805\\
2 & 4 & $10^4,10^4$ & 58.3190(18) & 58.3191 & 56.5273\\
2 & 4 & $10^5,10^5$ & 72.1309(18) & 72.1346 & 70.3428\\
2 & 8 & $10^4,10^4$ & 132.1780(18) & 132.1767 & 129.5376\\
2 & 16 & $10^4,10^4$ & 279.6225(18) & 279.6216 & 276.2204\\
2 & 4 & $10^4,4\times10^4$ & 62.6999(18) & 62.7011 & 60.6862\\
2 & 4 & $10^4,10^6$ & 73.7537(18) & 73.7540 & 70.3428\\
2 & 8 & $10^3,10^5$ & 133.8002(18) & 133.7961 & 129.5376\\
3 & 4 & $10^4,10^4,10^4$ & 75.3645(27) & 75.3658 & 70.3960\\
3 & 6 & $10^4,10^4,10^4$ & 131.1490(27) & 131.1470 & 124.4624\\
3 & 6 & $10^3,10^4,10^5$ & 133.8712(27) & 133.8733 & 124.4624\\
4 & 6 & $10^4$ (four times) & 158.803(4) & 158.804 & 145.946\\
4 & 16 & $10^4$ (four times) & 528.640(4) & 528.635 & 508.509\\
4 & 16 & $2,6,20,60\times10^3$ & 536.360(4) & 536.346 & 513.614\\
\bottomrule
\end{tabular}
\end{table}

\subsection{Exact Boundaries for Single-Antenna Receivers}

For $N=1$ the region can be computed to high accuracy from the scalar problem \eqref{eq:scalarproblem}. We discretise $q$ on a grid that is uniform in $\sqrt q$ with step proportional to $T^{-1/2}$, bin the output $s$ finely, and solve the Lagrangian form of \eqref{eq:scalarproblem} by a Blahut--Arimoto iteration \cite{blahut1972,arimoto1972} in which the multiplier of the power constraint is adjusted at every step. For the input law so obtained, the rate is then evaluated without binning, by quadrature from \eqref{eq:gramMI} and \eqref{eq:exactsph}, together with its CRB. This gives an achievable pair $(\eps,R)$, hence a point on or below the boundary. An upper bound on $R_T(\eps)$ follows from weak duality in the manner of \cite{lapidoth2003}: for every density $Q$ of the output $s$ and all multipliers $\nu',\lambda\ge0$,
\begin{multline}\label{eq:dualbound}
T\,R_T(\eps)\le\sup_{q\ge0}\Bigl[D\bigl(P_{s\mid q}\,\big\|\,Q\bigr)+\IT(gq)-T\nu'c_q-T\lambda q\Bigr]\\
+T\lambda P+T\nu'\eps ,
\end{multline}
where $c_q$ is the sensing cost of the lifting $r(q)$ (for $M=1$, $c_q=\kappa_{\mathrm s}/(q+\delta)$). We take for $Q$ the piecewise-constant density of the computed output law. The bound \eqref{eq:dualbound} is rigorous for the true supremum over $q\ge0$; we evaluate this supremum numerically, on a grid or by interpolation over the range of $q$ covered by the solver, so the resulting figures are numerical certificates and not proofs. With this understanding, points obtained in this way are called exact below, in the sense that no asymptotic approximation enters; the bound \eqref{eq:dualbound} measures their accuracy.

\begin{figure*}[t]
\centering
\includegraphics[width=\textwidth]{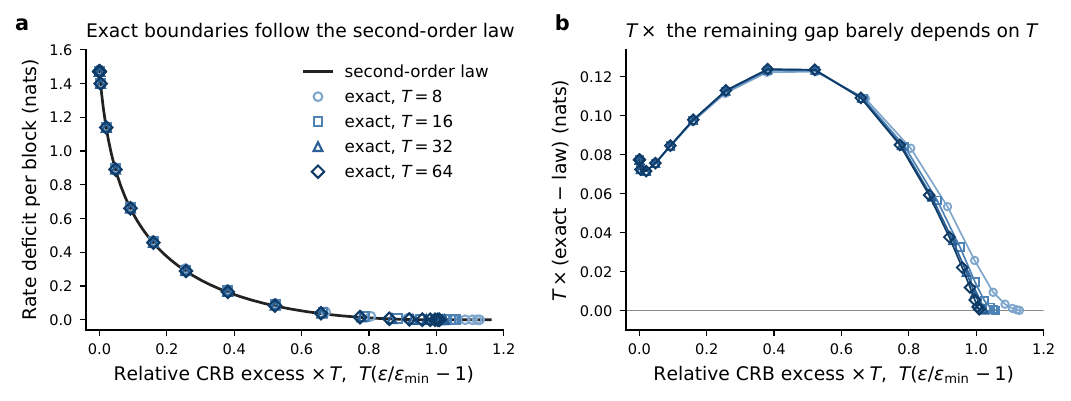}
\caption{Exact CRB--rate boundary for one transmit and one receive antenna ($P=100$) against the second-order law of Corollary~\ref{cor:iso}. (a) Rate deficit per block, $T(\log(1+P)-R)$, against the relative CRB excess times $T$; markers are computed boundary points (24 sensing prices per $T$, the seven largest of which give the same point), the line is the predicted curve. (b) $T$ times the vertical distance between the exact points and the curve.}
\label{fig:siso}
\end{figure*}

\emph{One transmit antenna} ($M=1$, $g=1$, $P=100$, $N_{\mathrm s}=1$, $\sigma_{\mathrm s}^2=\sigma_{\mathrm p}^2=1$). The outer bound has the single Pareto-optimal point $(\eps_{\min},\log(1+P))$, so Corollary~\ref{cor:iso} applies with $M=1$ and $\delta=1/T$. Fig.~\ref{fig:siso}(a) shows the exact boundary for $T=8,16,32,64$ in the coordinates of that corollary, $u=T(\eps/\eps_{\min}-1)$ and $T(\log(1+P)-R)$, together with the predicted curve $\frac12\phi(\tau^0+(1-\tau^0)\min\{1,u\,b^2/p^2\})$. The largest distance between the exact points and the curve is $0.0153$, $0.0077$, $0.0039$ and $0.0019$ nats per block for the four values of $T$, and $T$ times the distance is nearly the same function of $u$ for all of them (Fig.~\ref{fig:siso}(b)), which indicates a next term of order $1/T^2$ in \eqref{eq:corner}. The bound \eqref{eq:dualbound}, with the supremum taken over a continuum of $q$ (the first two terms are interpolated between points of a grid four times finer than the solver's; the cost terms are exact) and minimised over $\nu'$ and $\lambda$, exceeds the rate of every plotted point by less than $8\times10^{-4}$ nats per block. For the seven largest prices the computed law is the same pair of adjacent grid points around $q=P$, the grid's version of a single mass point. This is in line with \eqref{eq:freeze}, which puts the freezing threshold at $\nu/T=2.44\times10^{3}$, between the last price with a dithered law ($2.1\times10^{3}$) and the first of the seven ($3.6\times10^{3}$).

\emph{Two transmit antennas} ($M=2$, $g=1$, $P=63.2$, $N_{\mathrm s}=2$, $\sigma_{\mathrm s}^2=\sigma_{\mathrm p}^2=1$). Here the covariance-level optimum moves with the price: power is shifted from the user direction to the orthogonal one as $\nu$ grows, and Theorem~\ref{thm:second} applies in its general form. The cost depends on $T$ through $\delta=1/T$; the pairs used here belong to one regular family by Lemma~\ref{lem:regular}(b), since $\beta_0=3.9$ in \eqref{eq:beta0} for $\nu\kappa_{\mathrm s}\ge0.5$, against $\delta\le1/8$. Table~\ref{tab:miso} lists $T(\ell^\star(\nu)-V_T(\nu))$, computed as described above, next to $\Gamma(\nu)$ from Proposition~\ref{prop:wf}; because of $\delta=1/T$, the latter depends slightly on $T$. The difference halves when $T$ doubles. At $T=64$ the variance of the optimal law of $q$ times $T$ equals $3281$, $2410$, $1493$, $619$, $164$ and $8.6$ for the first six rows, against the water-filling values $\sigma^2_{11}=3282$, $2413$, $1496$, $620$, $164$ and $8.5$. In the last row all modes are frozen: the numerical optimum collapses to one or two adjacent grid points, and the entry is the value of the best single mass point, found by continuous optimisation of its location; its deficit is $\kT$, which tends to $\kappa$. Halving the grid steps (both at $T=8$, that of $q$ at $T=16$) changes the entries of the first six rows by less than $3\times10^{-6}$, and the Lagrangian form of the bound \eqref{eq:dualbound} at the solver's price, with the supremum taken over the grid, lies within $1.1\times10^{-3}$ of each of them (the largest distance occurs in the sixth row at $T=64$; in the first five rows it is below $2\times10^{-4}$).

\begin{table}[t]
\caption{Two transmit antennas, one receive antenna: exact value of $T(\ell^\star(\nu)-V_T(\nu))$ (computed numerically, see text) and second-order constant $\Gamma(\nu)$, in nats per block. The prices of the first six rows are $\nu\kappa_{\mathrm s}=0.5\cdot12000^{k/17}$ with $k=0,3,5,7,9,11$, shown rounded. Last row: best single mass point.}
\label{tab:miso}
\centering
\setlength{\tabcolsep}{3.5pt}
\begin{tabular}{@{}r cc cc cc cc@{}}
\toprule
 & \multicolumn{2}{c}{$T=8$} & \multicolumn{2}{c}{$T=16$} & \multicolumn{2}{c}{$T=32$} & \multicolumn{2}{c}{$T=64$}\\
\cmidrule(lr){2-3}\cmidrule(lr){4-5}\cmidrule(lr){6-7}\cmidrule(l){8-9}
$\nu\kappa_{\mathrm s}$ & exact & $\Gamma$ & exact & $\Gamma$ & exact & $\Gamma$ & exact & $\Gamma$\\
\midrule
0.50 & .0097 & .0085 & .0091 & .0085 & .0088 & .0086 & .0087 & .0086\\
2.62 & .0531 & .0477 & .0505 & .0479 & .0493 & .0480 & .0487 & .0481\\
7.92 & .1572 & .1460 & .1522 & .1466 & .1498 & .1470 & .1485 & .1471\\
23.9 & .3923 & .3798 & .3875 & .3812 & .3851 & .3819 & .3838 & .3822\\
72.2 & .7271 & .7192 & .7248 & .7208 & .7236 & .7216 & .7230 & .7220\\
218 & .9511 & .9446 & .9481 & .9449 & .9466 & .9450 & .9458 & .9450\\
6000 & .9423 & .9341 & .9382 & .9341 & .9361 & .9341 & .9351 & .9341\\
\bottomrule
\end{tabular}
\end{table}

\subsection{A $4\times4$ Example}\label{sec:bench}

We take the parameters of the target-response example of \cite{xiong2023}: $M=N=N_{\mathrm s}=4$, $T=16$, $P=M\cdot10^{2.4}$ (24~dB per antenna), $\sigma_{\mathrm s}^2=\sigma_{\mathrm p}^2=1$, and $\bH$ with independent $\mathcal{CN}(0,1/M)$ entries. In \cite{xiong2023} rates are averaged over the fading; we instead fix a channel draw, since our results are for a fixed channel, and report four independent draws, labelled A to D. All quantities below depend on $\bH$ only through the eigenvalues $g_1,\dots,g_4$ of $\bH^{\herm}\bH$, which are
\begin{equation*}
\begin{array}{@{}ll@{}}
\text{A:}&(2.412,\ 0.6908,\ 0.3826,\ 0.01342),\\
\text{B:}&(2.181,\ 0.7335,\ 0.2443,\ 0.03220),\\
\text{C:}&(2.180,\ 0.8024,\ 0.2229,\ 0.006479),\\
\text{D:}&(3.215,\ 1.659,\ 0.5411,\ 0.06574).
\end{array}
\end{equation*}
Here $\delta=1/T$ and the prices used satisfy $\nu\kappa_{\mathrm s}\ge0.4$, so that $\beta_0=10.0$ in \eqref{eq:beta0} and Lemma~\ref{lem:regular}(b) applies.

\begin{figure}[t]
\centering
\includegraphics[width=0.92\columnwidth]{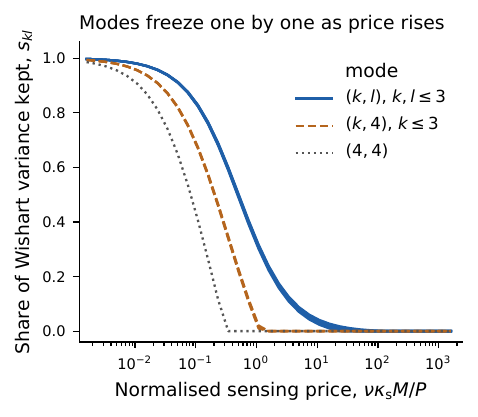}
\caption{Share $s_{kl}$ of the Wishart variance kept by each fluctuation mode under the water-filling rule \eqref{eq:wf}, channel A, $T=16$. Modes are indexed by the eigen-directions of $\bH^{\herm}\bH$ in decreasing order of gain; curves of the same type nearly coincide.}
\label{fig:modes}
\end{figure}

\emph{Mode shares.} Fig.~\ref{fig:modes} shows the shares \eqref{eq:share} for channel A as functions of the normalised price $\nu\kappa_{\mathrm s}M/P$. All shares start near one. By \eqref{eq:freeze}, the mode that pairs the weak eigen-direction with itself is the first to freeze, at a normalised price of $0.32$; the three modes that pair it with a strong direction follow between $1.13$ and $1.19$, and the six modes among the strong directions between $23$ and $151$.

\emph{Schemes.} For 37 prices between the two ends of the region we evaluate four inputs with mean sample covariance $\Rnu$: semi-unitary signalling (rate from Proposition~\ref{prop:exactsu}); Gaussian signalling (rate $C(\Rnu)$, CRB by Monte Carlo); the Gaussian dither of Proposition~\ref{prop:finite}(a) with the variances \eqref{eq:wf}; and the Schur-shrunk Wishart input of Proposition~\ref{prop:finite}(b). For the last two the rate is the lower bound \eqref{eq:finitebound}, with the expectations estimated from $2\times10^5$ (CRB, $C$) and $6\times10^4$ ($\kT$) samples; standard errors of the rates are at most $0.002$ nats per channel use. Since time sharing between blocks is linear in both rate and CRB, the achievable frontier of a set of schemes is the upper concave envelope of their points.

\begin{figure*}[t]
\centering
\includegraphics[width=\textwidth]{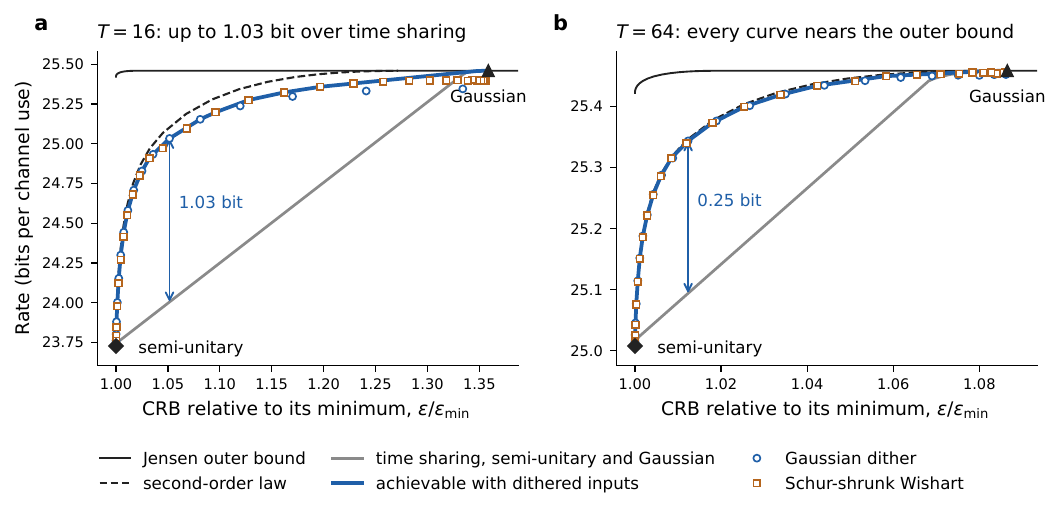}
\caption{CRB--rate tradeoff for channel A at 24~dB: (a) $T=16$, (b) $T=64$. Thin solid line: Jensen outer bound. Dashed: second-order law \eqref{eq:curve}, an asymptotic approximation and not a bound. Thick line: frontier achievable with semi-unitary, Gaussian, Gaussian-dither (circles) and Schur-shrunk-Wishart (squares) inputs and time sharing among them; the dithered rates are the lower bounds of Proposition~\ref{prop:finite}. Grey: time sharing between semi-unitary and Gaussian signalling only. The arrow marks the largest rate gap between the two frontiers.}
\label{fig:bench}
\end{figure*}

\emph{Results.} Fig.~\ref{fig:bench} shows the outcome for channel A and Table~\ref{tab:bench} summarises all channels. At $T=16$ semi-unitary signalling is $1.6$ to $2.3$ bits per channel use below capacity, and Gaussian signalling has a CRB $33\%$ to $48\%$ above the minimum. The dithered inputs fill most of the region between the time-sharing segment and the outer bound: the frontier is about one bit per channel use above time sharing at a CRB $5\%$ to $7\%$ above its minimum, and at equal rate the CRB is up to $15\%$ to $17\%$ lower. Near the sensing-optimal end the Gaussian dither traces the frontier; towards the Gaussian end, where the optimal shares are large and a Gaussian perturbation of the covariance would often leave the positive semidefinite cone, the Schur-shrunk Wishart input takes over. Over the whole range the achievable frontier lies at most $0.09$ bit below the second-order law at $T=16$, $0.024$ bit at $T=32$ and $0.006$ bit at $T=64$, a decay in proportion to $1/T^2$. Towards the Gaussian end the law is not a bound and is less accurate at $T=16$ (it reaches capacity at a relative CRB of $1.27$, whereas the capacity-achieving point is at $1.36$), as expected of an expansion with $M/T=1/4$. The gains over time sharing and the gap to the outer bound shrink in proportion to $1/T$ (Table~\ref{tab:bench}, Fig.~\ref{fig:bench}(b)).

\begin{table}[t]
\caption{$4\times4$ example at 24~dB: capacity $C_{\max}$ and semi-unitary rate $R_{\mathrm{SU}}$ at the minimum CRB (bits per channel use), relative CRB of Gaussian signalling, largest rate gain of the dithered frontier over time sharing between semi-unitary and Gaussian signalling (bits per channel use), and largest CRB reduction at equal rate.}
\label{tab:bench}
\centering
\setlength{\tabcolsep}{4pt}
\begin{tabular}{@{}lcccccc@{}}
\toprule
channel & $T$ & $C_{\max}$ & $R_{\mathrm{SU}}$ & $\eps_{\mathrm G}/\eps_{\min}$ & rate gain & CRB red.\\
\midrule
A & 16 & 25.46 & 23.73 & 1.359 & 1.03 & 16.2\%\\
B & 16 & 25.79 & 23.98 & 1.336 & 1.01 & 15.0\%\\
C & 16 & 24.12 & 22.50 & 1.477 & 1.00 & 17.4\%\\
D & 16 & 29.60 & 27.32 & 1.334 & 1.35 & 15.6\%\\
A & 32 & 25.46 & 24.59 & 1.164 & 0.50 & 7.8\%\\
A & 64 & 25.46 & 25.01 & 1.087 & 0.25 & 3.8\%\\
\bottomrule
\end{tabular}
\end{table}

Two caveats apply. The dithered frontier is an inner bound: the bracket in \eqref{eq:finitebound} is a lower bound on the information in the dither, and the product-form shares of the Schur-shrunk Wishart input are not the optimal ones. The remaining distance to the Jensen outer bound in Fig.~\ref{fig:bench}(a) is therefore an upper bound on what a better finite-$T$ design could still gain.

\section{Discussion and Conclusion}\label{sec:conclusion}

The CRB--rate region of MIMO ISAC with a known channel has a simple description once the coherence length is treated as a large parameter. To first order it is the covariance-level region of the Jensen bound. The first correction is of order $1/T$ and is governed by Gaussian divergences on the space of Hermitian matrices: $\kappa$ for semi-unitary signalling and, in general, the value $\Gamma(\nu)$ of a convex program in the covariance of an order-$T^{-1/2}$ dither of the sample covariance. For target-response estimation the program is solved by a water-filling rule over the modes of the channel. The picture that emerges refines the deterministic--random tradeoff: what is traded is the variance of the sample covariance, mode by mode, with a logarithmic return in rate against a linear cost in CRB.

Several limitations should be kept in mind.

\emph{Strict convexity.} Theorem~\ref{thm:second} needs a positive definite Hessian of the CRB at the covariance-level optimum. When the CRB has flat directions, fluctuations along them are free for sensing, and we expect the same statement with the sensing penalty restricted to the remaining directions; our converse argument does not cover this case.

\emph{Regime.} The expansion is in $1/T$ with $M$, $N$, the channel and the SNR fixed; its remainder is not uniform in the SNR, so statements that combine it with a high-SNR limit are to be read with $T\to\infty$ first (Section~\ref{sec:closed}). The numerical results at $T=4M$ show that the expansion is already informative there, but a treatment in which $M/T$ stays fixed would be needed to describe the neighbourhood of the Gaussian end accurately.

\emph{Channel knowledge and fading.} We assumed a fixed channel known at both ends. With block fading and channel knowledge at the transmitter, as in \cite{xiong2023}, the weighted objective is an average over channel states of the quantity studied here with a common price, and we expect the second-order term to be the average of $\Gamma$; a proof needs the estimates to hold uniformly over the channel law and is left open.

\emph{Finite-$T$ optimality.} The theory exhibits second-order optimal inputs and prescribes the mean and covariance of their sample covariance; it does not characterise all second-order optimal laws. The exactly optimal laws at finite $T$, which are discrete for one transmit antenna \cite{wwc2026b} and are characterised by variational conditions in general \cite{wwc2026}, are a finer object. Understanding how their atoms arrange themselves on the scale $T^{-1/2}$, and the term of order $1/T^2$ suggested by Fig.~\ref{fig:siso}(b), are natural next steps.

\emph{The high-SNR constant.} Remark~\ref{rem:xiong} affects the numerical value, not the structure, of results that use \cite[Th.~1]{xiong2023} for rank larger than one. The form of our expansion is that of the limit in \cite{du2026}; the two differ by an additive constant, and the exact evaluation supports ours. Because the expression of \cite{xiong2023} has been reused, an independent verification of both points would be worthwhile.

\appendices
\section{Proofs for Section~\ref{sec:exact}}\label{app:exact}

\subsection{Proof of Theorem~\ref{thm:gram}}

(i) Let $\bV$ be a Haar-distributed unitary $T\times T$ matrix independent of $(\bX,\bZ)$, and put $\bX'=\bX\bV$, $\bY'=\bH\bX'+\bZ$. Then $\bX'$ is right-unitarily invariant and $\bX'\bX'^{\herm}=\bX\bX^{\herm}$. Given $\bV$, the pair $(\bX,\bY'\bV^{\herm})=(\bX,\bH\bX+\bZ\bV^{\herm})$ has the law of $(\bX,\bY)$, because $\bZ\bV^{\herm}$ is independent of $(\bX,\bV)$ and distributed as $\bZ$; hence $I(\bX';\bY'\mid\bV)=I(\bX;\bY)$. Since $\bV\to\bX'\to\bY'$ is a Markov chain,
$I(\bX';\bY')=I(\bX',\bV;\bY')\ge I(\bX';\bY'\mid\bV)=I(\bX;\bY)$.

(ii) Let $P_{\bX}$ be right-unitarily invariant. Then so is the law of $\bY$, which has a density $p_{\bY}$; invariance gives $p_{\bY}(\bY)=f(\bY\bY^{\herm})$ for a function $f$ on $\Hp{N}$. For $T\ge N$ the polar decomposition $\bY=\bS^{1/2}\bQ_{\bY}$, $\bQ_{\bY}\in\St(N,T)$, is a bijection up to null sets, and Lebesgue measure factorises as $d\bY=c_{N,T}(\det\bS)^{T-N}\,d\bS\,\mu(d\bQ_{\bY})$ with a constant $c_{N,T}$; this is the computation that yields the complex Wishart density \cite{goodman1963,muirhead1982}. Therefore $\bS$ has density $c_{N,T}(\det\bS)^{T-N}f(\bS)$, the matrix $\bQ_{\bY}$ is uniform and independent of $\bS$, and
\begin{equation*}
h(\bY)=-\E\log f(\bS)=h(\bS)+(T-N)\E\log\det\bS+\log c_{N,T}.
\end{equation*}
The same holds for $\bZ$ and $\bS_0$. Since $I(\bX;\bY)=h(\bY)-h(\bZ)$, \eqref{eq:gramMI} follows. Given $\bX$, $\bS=(\bH\bX+\bZ)(\bH\bX+\bZ)^{\herm}$ with $\bH\bX\bX^{\herm}\bH^{\herm}=T\bH\tR\bH^{\herm}$, which is the definition of the noncentral Wishart law.

(iii) Let $\bX=(\bX\bX^{\herm})^{1/2}\bQ_{\bX}$ with a measurable choice of $\bQ_{\bX}\in\St(M,T)$, and let $\bV$ be as in (i). Then $\bX\bV$ has the law of $\bX$, and $\bQ_{\bX}\bV$ is uniform on $\St(M,T)$ and independent of $\bX$, hence of $\tR$; this is the stated representation. By the chain rule $I(\bX;\bY)=I(\tR;\bY)+I(\bQ;\bY\mid\tR)$. Conditionally on $\tR=\bR$ the input $(T\bR)^{1/2}\bQ$ is right-unitarily invariant with $\bS\sim\CW_N(T,\bI;T\bH\bR\bH^{\herm})$, so (ii) gives $I(\bQ;\bY\mid\tR=\bR)=\IT(\bH\bR\bH^{\herm})$. Moreover, conditionally on $\tR$, $\bQ_{\bY}$ is uniform and independent of $\bS$ by (ii); thus $\bQ_{\bY}$ is independent of $(\tR,\bS)$ and $I(\tR;\bY)=I(\tR;\bS,\bQ_{\bY})=I(\tR;\bS)$.

(iv) Since $\bH\widehat{\bR}\bH^{\herm}=\E[\bH\tR\bH^{\herm}\mid\bA]=\bA$, the output Gram matrix $\widehat{\bS}$ of the new input has, given $\bA$, the law $\CW_N(T,\bI;T\bA)$. This is also the conditional law of $\bS$ given $\bA$, because the law of $\bS$ given $\tR$ depends on $\tR$ only through $\bA$. Hence $\widehat{\bS}$ and $\bS$ have the same law and, by \eqref{eq:gramMI}, the two inputs have the same mutual information. The powers agree because $\E\tr\widehat{\bR}=\E\tr\tR$, and $\E\,c(\widehat{\bR})\le\E\,c(\tR)$ by the conditional Jensen inequality. \hfill$\blacksquare$

\subsection{Proof of Proposition~\ref{prop:exactsu}}

Let $\bA=\bH\bR\bH^{\herm}$, $\mathbf{G}_0=\bH(T\bR)^{1/2}$, so that $\mathbf{G}_0\mathbf{G}_0^{\herm}=T\bA$, and $\bY=\mathbf{G}_0\bQ+\bZ$. Since $\|\mathbf{G}_0\bQ\|^2=T\tr\bA$ for every $\bQ\in\St(M,T)$,
with $\beta(\bY)=\pi^{-NT}\exp(-\|\bY\|^2-T\tr\bA)$,
\begin{align*}
p(\bY\mid\bQ)&=\beta(\bY)\exp\bigl(2\,\mathrm{Re}\tr(\mathbf{G}_0^{\herm}\bY\bQ^{\herm})\bigr),\\
p(\bY)&=\beta(\bY)\,\Fzo\bigl(T;\mathbf{G}_0^{\herm}\bY\bY^{\herm}\mathbf{G}_0\bigr)
\end{align*}
by \eqref{eq:F01def}. The nonzero eigenvalues of $\mathbf{G}_0^{\herm}\bY\bY^{\herm}\mathbf{G}_0$ are those of $T\bA^{1/2}\bS\bA^{1/2}$. Taking the expectation of $\log[p(\bY\mid\bQ)/p(\bY)]$ with $\|\bY-\mathbf{G}_0\bQ\|^2=\|\bZ\|^2$, $\E\|\bZ\|^2=NT$ and $\E\|\bY\|^2=NT+T\tr\bA$ gives $I(\bQ;\bY)=2T\tr\bA-\E\log\Fzo(T;T\bA^{1/2}\bS\bA^{1/2})$, which equals $\IT(\bA)$ by Theorem~\ref{thm:gram}(iii). For $N=1$ the function reduces to ${}_0F_1(T;x)$. \hfill$\blacksquare$

\subsection{Proof of Corollary~\ref{cor:miso}}

For $N=1$, $\bA=g\,q$ is a scalar, and Theorem~\ref{thm:gram}(iii)--(iv) give \eqref{eq:misorate} with $\tR=r(q)$. For the cost \eqref{eq:ctr}, fix $q$ and the trace of $\bR$. In an orthonormal basis whose first vector is $\hat{\mathbf{h}}$, the diagonal entries of $(\bR+\delta\bI)^{-1}$ are at least the reciprocals of those of $\bR+\delta\bI$, and $x\mapsto1/(x+\delta)$ is convex, so
\begin{equation*}
\tr(\bR+\delta\bI)^{-1}\ \ge\ \frac{1}{q+\delta}+\frac{M-1}{\rho+\delta},
\end{equation*}
where $\rho=(\tr\bR-q)/(M-1)$, with equality for $\bR=q\hat{\mathbf{h}}\hat{\mathbf{h}}^{\herm}+\rho(\bI-\hat{\mathbf{h}}\hat{\mathbf{h}}^{\herm})$. If $\rho$ depends on $q$, replacing it by its mean keeps the power and, by convexity again, does not increase the expected cost; the rate depends on the law of $q$ only. \hfill$\blacksquare$

\section{Proofs for Section~\ref{sec:deficit}}\label{app:deficit}

\subsection{Proof of Lemma~\ref{lem:moments}}

Given $\bX$, write $\mathbf{M}_0=\bH\bX$, so that $\mathbf{M}_0\mathbf{M}_0^{\herm}=T\bA$ with $\bA=\bH\tR\bH^{\herm}$, and
$\bS-T(\bI+\bA)=\mathbf{M}_0\bZ^{\herm}+\bZ\mathbf{M}_0^{\herm}+(\bZ\bZ^{\herm}-T\bI)$. The conditional mean is zero. For $\bDelta\in\Hm{N}$, $\langle\bDelta,\mathbf{M}_0\bZ^{\herm}+\bZ\mathbf{M}_0^{\herm}\rangle=2\,\mathrm{Re}\tr(\bDelta\mathbf{M}_0\bZ^{\herm})$ has variance $2\|\bDelta\mathbf{M}_0\|^2=2T\tr(\bDelta\bA\bDelta)$, $\langle\bDelta,\bZ\bZ^{\herm}\rangle$ has variance $T\tr\bDelta^2$, and the two are uncorrelated since odd moments of $\bZ$ vanish. Thus $\Var(\langle\bDelta,\bS\rangle\mid\bX)=T\langle\bDelta,\cV_{\bA}\bDelta\rangle$. The unconditional statements follow from the law of total covariance, the linearity of $\bA\mapsto\cV_{\bA}$ and $\E[\bS\mid\bX]=T(\bI+\cH\tR)$. \hfill$\blacksquare$

\subsection{Two Uniform Limits}

Let $\bS_{\bA}\sim\CW_N(T,\bI;T\bA)$, $\bB=\bI+\bA$, and let $\mathbf{G}_{\bA}$ be Gaussian on $\Hm{N}$ with the mean $T\bB$ and covariance $T\cV_{\bA}$ of $\bS_{\bA}$, so that $h(\mathbf{G}_{\bA})=\frac{N^2}{2}\log(2\pi eT)+\frac12\log\det\cV_{\bA}$. Put $d_T(\bA)=h(\mathbf{G}_{\bA})-h(\bS_{\bA})\ge0$.

For a fixed law of independent and identically distributed summands, convergence of the entropy of normalised sums to that of the Gaussian is classical \cite{barron1986}. The first lemma is a statement of this kind for $\bS_{\bA}$ that is uniform in the noncentrality.

\begin{lemma}[Entropic central limit theorem]\label{lem:eclt}
For every compact $\mathsf{K}\subset\Hp{N}$, $\sup_{\bA\in\mathsf{K}}d_T(\bA)\to0$ as $T\to\infty$.
\end{lemma}

\begin{IEEEproof}
\emph{Blocks.} Let $T\ge2N$, $k=\lfloor T/N\rfloor$, $T=kN+r'$ and $\bA'=\frac{T}{kN}\bA$. The law of $\bS_{\bA}$ depends on $\mathbf{M}_0$ only through $\mathbf{M}_0\mathbf{M}_0^{\herm}$, so we may take $\mathbf{M}_0=[(N\bA')^{1/2},\dots,(N\bA')^{1/2},\mathbf{0}]$ with $k$ square blocks and $r'$ zero columns. Then
\begin{equation*}
\bS_{\bA}=\sum_{b=1}^{k}\bS_b+\bS_{\mathrm{rem}},
\end{equation*}
with $\bS_b$ independent and $\CW_N(N,\bI;N\bA')$ distributed, and an independent $\bS_{\mathrm{rem}}\sim\CW_N(r',\bI;0)$. Each $\bS_b$ has the density $p_{\bA'}(\bS)=c_N\,e^{-\tr\bS-N\tr\bA'}\Fzo(N;N\bA'^{1/2}\bS\bA'^{1/2})$ on the positive definite matrices \cite{james1964}. By \eqref{eq:F01def}, $\Fzo(N;\bXi\bXi^{\herm})\le\exp(2\sqrt N\|\bXi\|)$, so that $p_{\bA'}(\bS)\le c_N\exp(-\tr\bS+2N\sqrt{\|\bA'\|\tr\bS})$: the densities are bounded, and dominated by an integrable function, uniformly for $\bA'$ in a compact set; they are continuous in $(\bS,\bA')$ on $\{\bS\succ0\}$.

Let $\mathbf{U}_k=(kN)^{-1/2}\sum_{b\le k}(\bS_b-\E\bS_b)$, with covariance $\cV_{\bA'}$ and density $u_k^{\bA'}$, and $e_k(\bA')=\frac12\log\det(2\pi e\cV_{\bA'})-h(\mathbf{U}_k)\ge0$.

\emph{Step 1: pointwise convergence.} Fix $\bA'$. The summands have a bounded density, hence a square-integrable characteristic function, and the local limit theorem for densities \cite[Sec.~19]{bhattacharya2010} gives $\sup_{\mathbf{x}}|u_k^{\bA'}(\mathbf{x})-\varphi(\mathbf{x})|\to0$, $\varphi$ being the density of $\cN(0,\cV_{\bA'})$. In particular $u_k^{\bA'}\le c$ for all large $k$, and Fatou's lemma applied to the nonnegative functions $u_k\log(c/u_k)$ yields $\liminf_kh(\mathbf{U}_k)\ge h(\varphi)$. Hence $e_k(\bA')\to0$.

\emph{Step 2: monotonicity.} $\mathbf{U}_{2k}$ is $2^{-1/2}$ times the sum of two independent copies of $\mathbf{U}_k$, so $h(\mathbf{U}_{2k})\ge h(\mathbf{U}_k)$ by the entropy power inequality \cite{stam1959,dembo1991} and $e_{2k}\le e_k$.

\emph{Step 3: uniformity along $k=2^j$.} For $k\ge2$ the convolution $u_k^{\bA'}(\mathbf{x})$ is continuous in $\bA'$ for every $\mathbf{x}$, by dominated convergence, and bounded uniformly on compact sets. The Fatou argument of Step~1 then shows that $\bA'\mapsto h(\mathbf{U}_k)$ is lower semicontinuous, so $e_k$ is upper semicontinuous. The functions $e_{2^j}$, $j\ge1$, are upper semicontinuous, nonincreasing in $j$ and tend to zero pointwise; by Dini's theorem they tend to zero uniformly on compact sets.

\emph{Step 4: all $k$.} Write $k=\sum_{j\in J}2^j$. Then $\mathbf{U}_k=\sum_{j\in J}(2^j/k)^{1/2}\mathbf{U}^{(j)}$ with independent $\mathbf{U}^{(j)}$ distributed as $\mathbf{U}_{2^j}$, and the entropy power inequality in the form $h(\sum_j\lambda_j^{1/2}\bm\xi_j)\ge\sum_j\lambda_jh(\bm\xi_j)$ for independent random vectors $\bm\xi_j$ and $\sum_j\lambda_j=1$ \cite{dembo1991}, gives $e_k\le\sum_{j\in J}(2^j/k)\,e_{2^j}$. Given $\eta>0$ choose $j_0$ with $e_{2^j}\le\eta$ on the compact set for $j\ge j_0$. The remaining terms have total weight at most $2^{j_0}/k$ and satisfy $e_{2^j}\le e_1$, which is bounded on compact sets because $u_1$ is bounded. Hence $\sup e_k\le2\eta$ for large $k$.

\emph{Step 5: conclusion.} The centred and scaled matrix $T^{-1/2}(\bS_{\bA}-T\bB)$ equals $(kN/T)^{1/2}\mathbf{U}_k$ plus an independent term, so its entropy is at least $h(\mathbf{U}_k)+\frac{N^2}{2}\log\frac{kN}{T}$. Therefore
\begin{equation*}
d_T(\bA)\le e_k(\bA')+\tfrac12\log\frac{\det\cV_{\bA}}{\det\cV_{\bA'}}-\frac{N^2}{2}\log\frac{kN}{T}.
\end{equation*}
Since $1\le T/(kN)\le1+N/(T-N)$, the last two terms tend to zero uniformly, and $\bA'$ ranges over a compact set when $\bA$ does.
\end{IEEEproof}

\begin{lemma}[Expected log-determinant]\label{lem:logdet}
For every compact $\mathsf{K}\subset\Hp{N}$, uniformly in $\bA\in\mathsf{K}$,
\begin{multline*}
(T-N)\bigl[\E\log\det\bS_{\bA}-N\log T-\log\det\bB\bigr]\\
=-\tfrac12\Tr\bigl(\cB_{\bA}^{-1}\cV_{\bA}\bigr)+o(1).
\end{multline*}
\end{lemma}

\begin{IEEEproof}
Let $\widetilde{\bD}=(T\bB)^{-1/2}(\bS_{\bA}-T\bB)(T\bB)^{-1/2}$, so that $\log\det\bS_{\bA}=N\log T+\log\det\bB+\log\det(\bI+\widetilde{\bD})$, $\E\widetilde{\bD}=0$ and, by Lemma~\ref{lem:moments}, $\E\tr\widetilde{\bD}^2=T^{-1}\Tr(\cB_{\bA}^{-1}\cV_{\bA})$. Choosing $\mathbf{M}_0$ with entries of modulus $O(1)$ (for instance $\mathbf{M}_0=(T\bA)^{1/2}\bm\Psi$ with $\bm\Psi\in\St(N,T)$ made of rows of a Fourier matrix) exhibits $\bS_{\bA}-T\bB$ as a sum of $T$ independent centred terms with bounded moments; hence $\E\|\widetilde{\bD}\|^{2m}\le c_mT^{-m}$ and $|\E\tr\widetilde{\bD}^3|\le c\,T^{-2}$, uniformly on $\mathsf{K}$.

\emph{Upper bound.} For $x>-1$, $\log(1+x)\le x-\frac{x^2}{2}+\frac{x^3}{3}$. Applied to the eigenvalues of $\widetilde{\bD}$ this gives $\E\log\det(\bI+\widetilde{\bD})\le-\frac12\E\tr\widetilde{\bD}^2+O(T^{-2})$.

\emph{Lower bound.} For $|x|\le\frac12$, $\log(1+x)\ge x-\frac{x^2}{2}+\frac{x^3}{3}-\frac{x^4}{2}$. On the event $\mathsf{E}=\{\|\widetilde{\bD}\|\le\frac12\}$ this bounds $\log\det(\bI+\widetilde{\bD})$ from below by a polynomial whose expectation is $-\frac12\E\tr\widetilde{\bD}^2+O(T^{-2})$. The complement has probability $O(T^{-m})$ for every $m$. On it we use the Cauchy--Schwarz inequality together with $\E\log^2\det\bS_{\bA}=O(\log^2T)$, which holds because $\bS_{\bA}\succeq\bZ_2\bZ_2^{\herm}$ for a noise block $\bZ_2\in\C^{N\times(T-N)}$ (take $\mathbf{M}_0$ supported on $N$ columns) and $\log\det\bS_{\bA}\le N\log(\tr\bS_{\bA}/N)$. The contribution of $\mathsf{E}^{\mathrm c}$ is therefore $O(T^{-m/2}\log T)$.

Multiplying by $T-N$ gives the claim.
\end{IEEEproof}

\subsection{Proof of Theorem~\ref{thm:kappa}}

By \eqref{eq:IT} and \eqref{eq:hG},
\begin{multline*}
\kT(\bA)=T\log\det\bB-\bigl[h(\bS_{\bA})-h(\bS_0)\bigr]\\
-(T-N)\bigl[\E\log\det\bS_{\bA}-\E\log\det\bS_0\bigr].
\end{multline*}
By Lemma~\ref{lem:eclt}, $h(\bS_{\bA})-h(\bS_0)=\frac12\log\det\cV_{\bA}+o(1)$, since $\cV_0$ is the identity. By Lemma~\ref{lem:logdet}, applied at $\bA$ and at $0$, the last bracket times $T-N$ equals $(T-N)\log\det\bB-\frac12\Tr(\cB_{\bA}^{-1}\cV_{\bA})+\frac{N^2}{2}+o(1)$. Hence
\begin{multline*}
\kT(\bA)=N\log\det\bB-\tfrac12\log\det\cV_{\bA}\\
+\tfrac12\Tr\bigl(\cB_{\bA}^{-1}\cV_{\bA}\bigr)-\tfrac{N^2}{2}+o(1).
\end{multline*}
The operator $\cB_{\bA}$ has the eigenvalues $(1+a_i)(1+a_j)$, $1\le i,j\le N$, so $\log\det\cB_{\bA}=2N\log\det\bB$, and the right-hand side is $\KL(\cV_{\bA}\|\cB_{\bA})+o(1)$ by \eqref{eq:gdiv}. All remainders are uniform on compact sets. Finally $\cB_{\bA}^{-1}\cV_{\bA}$ has the eigenvalues $\tau_{ij}$ of \eqref{eq:tau0}, which gives \eqref{eq:kappa}. \hfill$\blacksquare$

\subsection{Proof of Corollary~\ref{cor:kappalimits}}

If $a_i=0$ or $a_j=0$ then $\tau_{ij}=1$ and $\phi(\tau_{ij})=0$. For $i,j\le r$ and large eigenvalues, $\tau_{ij}=(a_i+a_j)/(a_ia_j)\,(1+o(1))\to0$ and $\phi(\tau)=-\log\tau-1+\tau$, which gives (i). For small $\bA$, $1-\tau_{ij}=a_ia_j/((1+a_i)(1+a_j))$ and $\phi(1-x)=x^2/2+O(x^3)$, so $\kappa(\bA)=\frac14\sum_{i,j}a_i^2a_j^2\,(1+o(1))$, which is (ii). \hfill$\blacksquare$

\section{Proof of Proposition~\ref{prop:highsnr}}\label{app:highsnr}

The channel $\bQ\mapsto\mathbf{G}_0\bQ+\bZ$ with $\mathbf{G}_0\mathbf{G}_0^{\herm}=T\bA$ is unchanged, up to a unitary transformation of the output and $N-r$ output dimensions that carry noise only, if $\bA$ is replaced by the $r\times r$ matrix $\diag(a_1,\dots,a_r)$. We therefore take $N=r$ and $\bA=\diag(a_i)\succ0$, and write $\bD=T\bA=\diag(d_i)$, $d_i=Ta_i=\rho T\alpha_i$. Below, $c$ and $c'$ denote positive constants that depend on $r$, $T$ and the $\alpha_i$ but not on $\rho$, and $\|\cdot\|$ is the Frobenius norm.

\emph{Step 1: the argument of $\Fzo$.} By Proposition~\ref{prop:exactsu}, $\IT(\bA)=2\tr\bD-\E\log\Fzo(T;\bPhi\bPhi^{\herm})$ with
\begin{equation*}
\bPhi=\sqrt T\bA^{1/2}\bigl(\sqrt T\bA^{1/2}[\bI_r\ \mathbf{0}]+\bZ\bigr)=[\,\bD+\bDelta_1\ \ \bDelta_2\,],
\end{equation*}
where $[\bDelta_1\ \bDelta_2]=\bD^{1/2}\bZ$, $\bDelta_1\in\C^{r\times r}$. Let $x_j=\sigma_j(\bPhi)^2$ be the eigenvalues of $\bPhi\bPhi^{\herm}$ and $y_j=x_j^{-1/2}$.

\emph{Step 2: large-argument form of $\Fzo$.} We need the large-argument behaviour of the Bessel functions in \eqref{eq:F01det} in a form that can be inserted into a determinant whose columns may nearly coincide. For a fixed order $b-1$, the function $z\mapsto e^{-z}(2\pi z)^{1/2}I_{b-1}(z)$ is analytic in the half-plane $\mathrm{Re}\,z>0$ and has an asymptotic expansion in powers of $1/z$, with leading term $1$, as $z\to\infty$ in every closed subsector \cite[\S10.40(i)]{olver2010}; for functions analytic in a sector such an expansion may be differentiated term by term \cite[\S2.1(ii)]{olver2010}. Hence
\begin{equation}\label{eq:ub}
u_b(y)=e^{-2/y}\Bigl(\frac{4\pi}{y}\Bigr)^{1/2}I_{b-1}\Bigl(\frac2y\Bigr),\qquad y>0,
\end{equation}
has an asymptotic power series in $y$ as $y\downarrow0$ together with each of its derivatives. All derivatives of $u_b$ therefore have finite limits at $0$, and $u_b$ extends to an infinitely differentiable function on $[0,\infty)$ with $u_b(0)=1$. In terms of $u_b$, ${}_0F_1(b;x)=\Gamma(b)\,(2\sqrt\pi)^{-1}x^{(1-2b)/4}e^{2\sqrt x}\,u_b(x^{-1/2})$, and the entry $(i,j)$ of the determinant in \eqref{eq:F01det}, with $n=r$ and $b=T-i+1$, is
\begin{equation*}
\frac{\Gamma(T-i+1)}{2\sqrt\pi}\,e^{2\sqrt{x_j}}\,x_j^{\,r-\frac T2-\frac14}\,y_j\cdot y_j^{\,i-1}\,u_{T-i+1}(y_j).
\end{equation*}

\begin{lemma}[Alternants]\label{lem:alternant}
Let $u_1,\dots,u_n$ be real functions that are $n$ times continuously differentiable on $[0,y_0]$, with $u_i(0)=1$. There is a constant $c$, which depends only on $n$, $y_0$ and bounds on the derivatives of the $u_i$ up to order $n$, such that for all distinct $y_1,\dots,y_n\in(0,y_0]$
\begin{equation}\label{eq:alternant}
\det\bigl[y_j^{\,i-1}u_i(y_j)\bigr]_{i,j=1}^{n}=(1+\theta)\prod_{i<j}(y_j-y_i)
\end{equation}
with $|\theta|\le c\max_jy_j$.
\end{lemma}

\begin{IEEEproof}
Let $f_i(y)=y^{i-1}u_i(y)$ and let $f[y_1,\dots,y_k]$ denote divided differences. Newton's interpolation formula at the nodes, $f(y_j)=\sum_{k=1}^{n}f[y_1,\dots,y_k]\prod_{m<k}(y_j-y_m)$ for $j=1,\dots,n$, writes the matrix $[f_i(y_j)]_{i,j}$ as the product of $[f_i[y_1,\dots,y_k]]_{i,k}$ and a triangular matrix with diagonal entries $\prod_{m<k}(y_k-y_m)$. The determinant in \eqref{eq:alternant} is therefore $\det[f_i[y_1,\dots,y_k]]_{i,k}$ times $\prod_{m<k}(y_k-y_m)$. By the mean-value theorem for divided differences, $f_i[y_1,\dots,y_k]=f_i^{(k-1)}(\xi_{ik})/(k-1)!$ with $0<\xi_{ik}\le\max_jy_j$. The matrix $[f_i^{(k-1)}(0)/(k-1)!]_{i,k}$ holds the Taylor coefficients of the $f_i$ at $0$; it is upper triangular with unit diagonal and bounded entries, and each of its entries changes by at most a constant times $\max_jy_j$ when $0$ is replaced by $\xi_{ik}$, the derivatives $f_i^{(k)}$, $k\le n$, being bounded. Hence $\det[f_i[y_1,\dots,y_k]]=1+\theta$ with $|\theta|\le c\max_jy_j$.
\end{IEEEproof}

By \eqref{eq:alternant} with $u_i=u_{T-i+1}$, the determinant of $[y_j^{\,i-1}u_{T-i+1}(y_j)]$ equals $(1+\theta)\prod_{i<j}(y_j-y_i)$. Since $(y_j-y_i)/(x_i-x_j)=[\sqrt{x_ix_j}(\sqrt{x_i}+\sqrt{x_j})]^{-1}$ and $\log y_j=-\frac12\log x_j$,
\begin{multline}\label{eq:F01large}
\log\Fzo(T;\bPhi\bPhi^{\herm})=\sum_{i=1}^{r}\log\Gamma(T-i+1)-r\log(2\sqrt\pi)\\
+2\sum_j\sqrt{x_j}+\Bigl(r-\frac T2-\frac34\Bigr)\sum_j\log x_j\\
-\sum_{i<j}\Bigl[\tfrac12\log(x_ix_j)+\log(\sqrt{x_i}+\sqrt{x_j})\Bigr]+\log(1+\theta),
\end{multline}
where $|\theta|\le c\,(\min_jx_j)^{-1/2}$ as soon as $\min_jx_j\ge1$. Both sides are continuous in the $x_j$, so \eqref{eq:F01large} also holds when some of them coincide.

\emph{Step 3: a good event.} Let $\mathsf{G}=\{\|\bZ\|\le\rho^{1/8}\}$. As $\E\,e^{\|\bZ\|^2/2}=2^{rT}$, $\Pr(\mathsf{G}^{\mathrm c})\le2^{rT}\exp(-\rho^{1/4}/2)$, which decays faster than any power of $\rho$. By \eqref{eq:F01def} and $\|\bQ\|=\sqrt r$ on $\St(r,T)$, $|\log\Fzo(T;\bPhi\bPhi^{\herm})|\le2\sqrt r\,\|\bPhi\|\le c\rho(1+\|\bZ\|)$. By the Cauchy--Schwarz inequality the event $\mathsf{G}^{\mathrm c}$ therefore contributes $o(1)$ to $\E\log\Fzo(T;\bPhi\bPhi^{\herm})$, and likewise to the expectation of any fixed polynomial in $\rho$, $\log\rho$ and the entries of $\bZ$ and $\bZ^{\herm}$. On $\mathsf{G}$, Weyl's inequality for singular values gives $|\sqrt{x_j}-d_j|\le\|\bD^{1/2}\bZ\|\le c\rho^{5/8}$ when the $x_j$ and the $d_j$ are put in decreasing order. Hence, uniformly on $\mathsf{G}$ and for large $\rho$: $\min_jx_j\ge c'\rho^2$; $\log(1+\theta)=O(\rho^{-1})$; $\sum_j\log x_j=2\sum_i\log d_i+O(\rho^{-3/8})$; and the pair terms of \eqref{eq:F01large} sum to $\sum_{i<j}[\log(d_id_j)+\log(d_i+d_j)]+O(\rho^{-3/8})$.

\emph{Step 4: the nuclear norm.} The term $\sum_j\sqrt{x_j}=\tr(\bPhi\bPhi^{\herm})^{1/2}$ is the nuclear norm of $\bPhi$ and must be expanded to second order, because its fluctuation of relative order $\rho^{-1/2}$ acts on a quantity of order $\rho$. Write $\bPhi\bPhi^{\herm}=\bD^2+\mathbf{E}$, $\mathbf{E}=\mathbf{E}_1+\mathbf{E}_2$, with $\mathbf{E}_1=\bD\bDelta_1^{\herm}+\bDelta_1\bD$ and $\mathbf{E}_2=\bDelta_1\bDelta_1^{\herm}+\bDelta_2\bDelta_2^{\herm}$. On $\mathsf{G}$, $\|\mathbf{E}\|\le c\rho^{13/8}$, so that for large $\rho$ and $0\le t\le1$ the eigenvalues of $\bD^2+t\mathbf{E}$ exceed $c'\rho^2$. Let $f(x)=\sqrt x$ and $\varphi(t)=\tr f(\bD^2+t\mathbf{E})$. For a Hermitian matrix $\mathbf{M}$ with eigenvalues $\lambda_i$ and a function $g$ analytic near them, the resolvent formula $g(\mathbf{M})=(2\pi\mathrm{i})^{-1}\oint g(z)(z-\mathbf{M})^{-1}dz$ \cite[Ch.~I]{kato1995} shows that, in an eigenbasis of $\mathbf{M}$, the first two derivatives of $t\mapsto g(\mathbf{M}+t\mathbf{E})$ at $t=0$ are the matrices with entries
\begin{equation*}
g^{[1]}(\lambda_i,\lambda_k)\,E_{ik}\quad\text{and}\quad2\sum_jg^{[2]}(\lambda_i,\lambda_j,\lambda_k)\,E_{ij}E_{jk},
\end{equation*}
where $g^{[1]}$ and $g^{[2]}$ are the divided differences of $g$ of first and second order. Applied to $g=f'$, with $\varphi'(t)=\tr[f'(\bD^2+t\mathbf{E})\mathbf{E}]$, $(f')^{[1]}(d_i^2,d_j^2)=-[2d_id_j(d_i+d_j)]^{-1}$ and $|g^{[2]}|\le\frac12\sup|g''|$, this gives $\varphi(0)=\tr\bD$,
\begin{equation*}
\varphi'(0)=\sum_i\frac{E_{ii}}{2d_i},\qquad\varphi''(0)=-\frac12\sum_{i,j}\frac{|E_{ij}|^2}{d_id_j(d_i+d_j)},
\end{equation*}
and, by the second formula applied at $\bD^2+t\mathbf{E}$, $|\varphi'''(t)|\le\sup_{x\ge c'\rho^2}|f'''(x)|\,\|\mathbf{E}\|^3\le c\rho^{-5}\|\mathbf{E}\|^3$. By Taylor's formula, on $\mathsf{G}$,
\begin{equation}\label{eq:nucexp}
\sum_j\sqrt{x_j}=\tr\bD+\sum_i\frac{E_{ii}}{2d_i}-\frac14\sum_{i,j}\frac{|E_{ij}|^2}{d_id_j(d_i+d_j)}+O\bigl(\rho^{-1/8}\bigr).
\end{equation}
The entries of $\bD^{1/2}\bZ$ are independent with $\E|(\bDelta_1)_{ij}|^2=d_i$; $\mathbf{E}_1$ is linear and $\mathbf{E}_2$ quadratic in $\bZ$. Hence $\E(\mathbf{E}_1)_{ii}=0$, $\E(\mathbf{E}_2)_{ii}=Td_i$, $\E|(\mathbf{E}_1)_{ij}|^2=d_id_j(d_i+d_j)$ for all $i,j$, $\E[(\mathbf{E}_1)_{ij}\overline{(\mathbf{E}_2)_{ij}}]=0$ as an odd moment, and $\E|(\mathbf{E}_2)_{ij}|^2=O(\rho^2)$. Taking expectations in \eqref{eq:nucexp}, where the restriction to $\mathsf{G}$ changes each term by $o(1)$ only (Step~3),
\begin{equation}\label{eq:nuc}
\E\Bigl[\sum_j\sqrt{x_j}\,;\mathsf{G}\Bigr]=\tr\bD+\frac{rT}{2}-\frac{r^2}{4}+o(1).
\end{equation}

\emph{Step 5: collecting terms.} By Step~3, $\E\log\Fzo(T;\bPhi\bPhi^{\herm})$ is, up to $o(1)$, the expectation over $\mathsf{G}$ of the right-hand side of \eqref{eq:F01large}. Inserting \eqref{eq:nuc} and the estimates of Step~3,
\begin{multline*}
\IT(\bA)=-\sum_i\log\Gamma(T-i+1)+r\log(2\sqrt\pi)-r\Bigl(T-\frac r2\Bigr)\\
+\Bigl(T+\frac32-2r\Bigr)\sum_i\log d_i\\
+\sum_{i<j}\bigl[\log(d_id_j)+\log(d_i+d_j)\bigr]+o(1).
\end{multline*}
Since $\sum_{i<j}\log(d_id_j)=(r-1)\sum_i\log d_i$, the coefficient of $\sum_i\log d_i$ is $T-r+\frac12$, and
$(T-r+\frac12)\sum_i\log d_i+\sum_{i<j}\log(d_i+d_j)=(T-\frac r2)\sum_i\log d_i+\sum_{i<j}\log\frac{d_i+d_j}{\sqrt{d_id_j}}$. Substituting $d_i=Ta_i$ gives $(T-\frac r2)\sum_i\log a_i+r(T-\frac r2)\log T+\sum_{i<j}\log\frac{a_i+a_j}{\sqrt{a_ia_j}}$, and \eqref{eq:highsnr} follows. \hfill$\blacksquare$

\emph{The volume computation.} The image of $\St(r,T)$ under $\bQ\mapsto\bD^{1/2}\bQ$ is a compact manifold of real dimension $2rT-r^2$ in $\C^{r\times T}$. The tangent space of $\St(r,T)$ at $\bQ$ consists of the matrices $\bm\Omega\bQ+\mathbf{K}\bQ_\perp$ with $\bm\Omega$ skew-Hermitian, $\mathbf{K}\in\C^{r\times(T-r)}$ and $\bQ_\perp$ an orthonormal complement, and $\|\bD^{1/2}(\bm\Omega\bQ+\mathbf{K}\bQ_\perp)\|^2=\|\bD^{1/2}\bm\Omega\|^2+\|\bD^{1/2}\mathbf{K}\|^2$. The Jacobian of the map is therefore the constant
\begin{equation*}
(\det\bD)^{T-r}\cdot\prod_id_i^{1/2}\prod_{i<j}\frac{d_i+d_j}{2},
\end{equation*}
and the volume of $\St(r,T)$ in the Euclidean metric of $\C^{r\times T}$ is $2^{r(r+1)/2}\pi^{rT-r(r-1)/2}/\prod_{i=1}^{r}\Gamma(T-i+1)$; this follows from the polar factorisation of Lebesgue measure used in the proof of Theorem~\ref{thm:gram} and is $2^{r(r-1)/2}$ times the product $\prod_{k=T-r+1}^{T}2\pi^k/(k-1)!$ of unit-sphere areas (for $r=T=2$: $8\pi^3$ against $4\pi^3$). The logarithm of the product, minus $(rT-\frac{r^2}{2})\log(\pi e)$ for the entropy of the noise in the tangent directions, is again the right-hand side of \eqref{eq:highsnr}. The same computation is carried out, with a rigorous passage from volume to entropy, in \cite[App.~D]{du2026}; the Jacobian there is the one above, but the volume of $\St(r,T)$ is taken as $\prod_{k=T-r+1}^{T}2\pi^k/(k-1)!$, which is the source of the difference $\frac{r(r-1)}{2}\log2$ noted in Remark~\ref{rem:xiong}. We use the volume computation as a check only; the proof is the one given above.

\section{Proofs for Section~\ref{sec:second}}\label{app:second}

Throughout, $\mathcal{K}$ is a regular family with constants $r_0$, $\mu$ and $K$ (Definition~\ref{def:regular}) and $(\nu,c)\in\mathcal{K}$. The constants $\varrho$, $\kappa_1$, $\bar\kappa$, $L$, $c_0,c_1,\dots$ and the terms $o(\cdot)$ and $O(\cdot)$ below depend on $M$, $N$, $\bH$, $P$, $r_0$, $\mu$ and $K$ only; in particular they are the same for all pairs of the family and do not depend on the input law. This gives the uniformity claimed in Theorem~\ref{thm:second}. Norms of matrices are Frobenius norms; note that $\|\Rnu\|\le\tr\Rnu\le P$.

\subsection{Regular Families}

\begin{lemma}[Two regular families]\label{lem:regular}
\begin{enumerate}
\item[(a)] Let $c$ be as in Assumption~\ref{ass:c} and let $\mathsf{N}\subset(0,\infty)$ be a compact set of prices at each of which Assumption~\ref{ass:reg} holds. Then $\{(\nu,c):\nu\in\mathsf{N}\}$ is a regular family.
\item[(b)] In Example~\ref{ex:tr}, let $\tilde{\mathsf{N}}\subset(0,\infty)$ be compact with smallest element $\tilde\nu_0$, and let
\begin{equation}\label{eq:beta0}
0<\delta_0<\beta_0=P\,\Bigl(\frac{\tilde\nu_0}{MP+\tilde\nu_0M^2}\Bigr)^{1/2}.
\end{equation}
Then the pairs $(\nu,c)$ with $c=\kappa_{\mathrm s}\tr(\,\cdot+\delta\bI)^{-1}$, $\kappa_{\mathrm s}>0$, $\nu\kappa_{\mathrm s}\in\tilde{\mathsf{N}}$ and $0<\delta\le\delta_0$ form a regular family, with $r_0=\beta_0-\delta_0$.
\end{enumerate}
\end{lemma}

\begin{IEEEproof}
(a) We first show that $\nu\mapsto\Rnu$ is continuous on $\mathsf{N}$. Let $\nu_n\to\nu$ in $\mathsf{N}$ and, along a subsequence, $\bR_{\nu_n}\to\bR'$. For every feasible $\bR$, $\ell_{\nu_n}(\bR_{\nu_n})\ge\ell_{\nu_n}(\bR)\to\ell_\nu(\bR)$, while $\limsup_n\ell_{\nu_n}(\bR_{\nu_n})\le\ell_\nu(\bR')$ because $C$ is continuous and $c$ is lower semicontinuous. Hence $\bR'$ maximises $\ell_\nu$, and $\bR'=\Rnu$ by uniqueness. The set $\{\Rnu:\nu\in\mathsf{N}\}$ is therefore compact, and the smallest eigenvalue of $\Rnu$ is bounded away from zero on $\mathsf{N}$. The function $c$ is three times continuously differentiable on an open set that contains this compact set, hence on a closed neighbourhood of it of some radius $\varrho'>0$, with bounded derivatives there. Finally, the smallest eigenvalue of $\nu\nabla^2c(\Rnu)$ is a continuous and positive function of $\nu\in\mathsf{N}$. Conditions (i)--(iii) of Definition~\ref{def:regular} follow, with $r_0\le2\varrho'$.

(b) Here $\nu c=\tilde\nu\tr(\,\cdot+\delta\bI)^{-1}$ with $\tilde\nu=\nu\kappa_{\mathrm s}$. By the first subsection of Appendix~\ref{app:closed}, the maximiser of $\ell_\nu$ is unique and equals $\bV\diag(p)\bV^{\herm}$, where $p$ maximises $\Phi(p)=\sum_k[\log(1+g_kp_k)-\tilde\nu/(p_k+\delta)]$ over $p\ge0$, $\sum_kp_k\le P$. Since $\Phi$ is increasing in each $p_k$, $\sum_kp_k=P$, and there is $\lambda>0$ such that
\begin{equation*}
\frac{\partial\Phi}{\partial p_k}=\frac{g_k}{1+g_kp_k}+\frac{\tilde\nu}{(p_k+\delta)^2}
\end{equation*}
equals $\lambda$ if $p_k>0$ and is at most $\lambda$ if $p_k=0$. Some $k$ has $p_k\ge P/M$, whence $\lambda\le M/P+\tilde\nu M^2/P^2$. For every $k$, $\tilde\nu/(p_k+\delta)^2\le\lambda$, so that
\begin{equation*}
p_k+\delta\ \ge\ \Bigl(\frac{\tilde\nu}{\lambda}\Bigr)^{1/2}\ \ge\ P\,\Bigl(\frac{\tilde\nu}{MP+\tilde\nu M^2}\Bigr)^{1/2}\ \ge\ \beta_0,
\end{equation*}
the last expression but one being increasing in $\tilde\nu$. Thus $p_k\ge\beta_0-\delta_0=r_0$, which is (i). On the ball of (ii), $\bR+\delta\bI\succeq(r_0/2)\bI$, so the second and third derivatives of $\bR\mapsto\tilde\nu\tr(\bR+\delta\bI)^{-1}$ are bounded in norm by $2\tilde\nu(2/r_0)^3$ and $6\tilde\nu(2/r_0)^4$, and $\tilde\nu\le\max\tilde{\mathsf{N}}$. By \eqref{eq:hessmodes}, $\nu\nabla^2c(\Rnu)[\bW,\bW]\ge2\tilde\nu_0\|\bW\|^2/(P+\delta_0)^3$, which is (iii).
\end{IEEEproof}

\subsection{Preliminaries}

\emph{(P1) Multiplier.} The problem \eqref{eq:lstar} is concave with a strictly feasible point in the interior of the domain of $c$, so there is $\lambda\ge0$ with $\lambda(\tr\Rnu-P)=0$ such that $\Rnu$ maximises
\begin{equation*}
f_\nu(\bR)=\ell_\nu(\bR)-\lambda(\tr\bR-P)
\end{equation*}
over $\Hp{M}$, and $f_\nu(\Rnu)=\ell^\star(\nu)$. As $\Rnu\succ0$ and $c$ is differentiable at $\Rnu$, $\nabla f_\nu(\Rnu)=0$, and $-\nabla^2f_\nu(\Rnu)\succeq\nu\nabla^2c(\Rnu)\succeq\mu\,\mathcal{I}$.

\emph{(P2) Growth.} Let $\varrho=\min\{r_0/2,\mu/(2K)\}$ and $\kappa_1=\frac\mu4\min\{1,\varrho\}$. Then
\begin{equation}\label{eq:growth}
f_\nu(\bR)\le\ell^\star(\nu)-\kappa_1\min\bigl\{\|\bR-\Rnu\|^2,\|\bR-\Rnu\|\bigr\}
\end{equation}
for all $\bR\in\Hp{M}$. Indeed, the ball $\mathsf{U}=\{\bR:\|\bR-\Rnu\|\le\varrho\}$ consists of positive definite matrices, and on it the Hessian of $\nu c$ is at least $\mu-K\varrho\ge\mu/2$ by (ii) and (iii) of Definition~\ref{def:regular}. Since $C$ is concave, (P1) and Taylor's formula give $f_\nu(\bR)\le\ell^\star(\nu)-\frac\mu4\|\bR-\Rnu\|^2$ on $\mathsf{U}$. Outside $\mathsf{U}$, the concavity of $f_\nu$ along the segment from $\Rnu$ to $\bR$ gives $f_\nu(\bR)\le\ell^\star(\nu)-\frac{\mu\varrho}{4}\|\bR-\Rnu\|$.

\emph{(P3) Hessian of $C$.} For $\bR\in\Hp{M}$, $\bA=\bH\bR\bH^{\herm}$ and $\bW\in\Hm{M}$, $\nabla^2C(\bR)[\bW,\bW]=-\tr(\bB^{-1}\cH\bW\,\bB^{-1}\cH\bW)=-\langle\cH\bW,\cB_{\bA}^{-1}\cH\bW\rangle$. Hence, for a zero-mean $\bW$ with covariance operator $\bm\Sigma$, $\E\,\nabla^2C(\bR)[\bW,\bW]=-\Tr(\cB_{\bA}^{-1}\cH\bm\Sigma\cH^*)$.

\emph{(P4) An identity.} By \eqref{eq:gdiv} and \eqref{eq:kappa}, for every $\bm\Sigma\succeq0$,
\begin{multline}\label{eq:identity}
D_{\bR}(\bm\Sigma)=\kappa(\bA)+\tfrac12\Tr\bigl(\cB_{\bA}^{-1}\cH\bm\Sigma\cH^*\bigr)\\
-\tfrac12\log\det\bigl(\mathcal{I}+\cV_{\bA}^{-1}\cH\bm\Sigma\cH^*\bigr),
\end{multline}
which is \eqref{eq:threeterms}.

\emph{(P5) Continuity of the program.} For $\mR\in\mathsf{U}$ let $\Gamma_{\mR}=\min_{\bm\Sigma\succeq0}\{D_{\mR}(\bm\Sigma)+\frac\nu2\langle\nabla^2c(\mR),\bm\Sigma\rangle\}$, so that $\Gamma(\nu)=\Gamma_{\Rnu}$. The objective is convex in $\bm\Sigma$ and nonnegative, and it is bounded below by $\frac\mu4\Tr\bm\Sigma$ because $\nu\nabla^2c\succeq\frac\mu2\mathcal{I}$ on $\mathsf{U}$. Its value at $\bm\Sigma=0$ is $\kappa(\bH\mR\bH^{\herm})\le\bar\kappa$, where $\bar\kappa$ is the maximum of the continuous function $\bR\mapsto\kappa(\bH\bR\bH^{\herm})$ over $\{\bR\in\Hp{M}:\|\bR\|\le P+\varrho\}$. Minimisers therefore satisfy $\Tr\bm\Sigma\le4\bar\kappa/\mu$; in particular $\Gamma(\nu)\le\bar\kappa$ and $\Tr\bm\Sigma_\nu\le4\bar\kappa/\mu$. On the set of such $\bm\Sigma$ the objective is Lipschitz in $\mR\in\mathsf{U}$ with a constant $L$: the divergence is a smooth function of $(\bH\mR\bH^{\herm},\cH\bm\Sigma\cH^*)$, both $\cV_{\bA}$ and $\cB_{\bA}$ being bounded below by the identity, and the Hessian of $\nu c$ is $K$-Lipschitz on $\mathsf{U}$. Hence $|\Gamma_{\mR}-\Gamma(\nu)|\le L\|\mR-\Rnu\|$ on $\mathsf{U}$.

\emph{(P6) The noise-only Gram matrix.} Let $\bS_0$ have the central law $\CW_N(T,\bI;0)$ with $T\ge N$. In the coordinates $(S_{ii},\mathrm{Re}\,S_{ij},\mathrm{Im}\,S_{ij})$ its density is \cite{goodman1963}
\begin{equation*}
\frac{(\det\bS)^{T-N}\,e^{-\tr\bS}}{\pi^{N(N-1)/2}\prod_{i=1}^{N}\Gamma(T-i+1)},
\end{equation*}
and $\E\log\det\bS_0=\sum_{i=1}^{N}\psi(T-i+1)$ with $\psi$ the digamma function. Hence $h(\bS_0)=\frac{N^2}{2}\log(2\pi eT)-\Delta_{N,T}$ with the explicit constant $\Delta_{N,T}\ge0$ of Proposition~\ref{prop:finite}(b). Stirling's formula in the forms $\log\Gamma(T-i+1)=(T-i+\frac12)\log T-T+\frac12\log(2\pi)+o(1)$ and $\psi(T-i+1)=\log T-(i-\frac12)/T+O(T^{-2})$ gives
\begin{align}
\Delta_{N,T}&\to0,\label{eq:noiseent}\\
(T-N)\bigl[\E\log\det\bS_0-N\log T\bigr]&=-\tfrac{N^2}{2}+o(1).\label{eq:noiselogdet}
\end{align}
No limit theorem is involved.

\subsection{Converse}

Let $P_{\bX}$ satisfy $\E\tr\tR\le P$. By Theorem~\ref{thm:gram}(i) we may assume that it is right-unitarily invariant. With $\lambda$ from (P1) and $g(\bR)=\nu c(\bR)+\lambda(\tr\bR-P)$, so that $C-g=f_\nu$,
\begin{equation}\label{eq:Ldef}
I(\bX;\bY)-T\nu\,\E\,c(\tR)\le\mathsf{L}(P_{\bX}):=I(\bX;\bY)-T\,\E\,g(\tR).
\end{equation}
We show that $\mathsf{L}(P_{\bX})\le T\ell^\star(\nu)-\Gamma(\nu)+o(1)$ with an $o(1)$ that depends neither on $P_{\bX}$ nor on the pair $(\nu,c)\in\mathcal{K}$.

\emph{Step 1: two general bounds.} By \eqref{eq:decomp} and $\kT\ge0$,
\begin{equation}\label{eq:B1}
I(\bX;\bY)\le I(\tR;\bS)+T\,\E\,C(\tR).
\end{equation}
Next, for $T\ge2N$,
\begin{equation}\label{eq:B2}
I(\tR;\bS)\le\frac{N^2}{2}\log T+N^2\log\Bigl(1+\frac{\|\bH\|^2}{N}\E\tr\tR\Bigr)+c_0,
\end{equation}
with $c_0$ depending on $N$ only. To see this, note that among laws on $\Hp{N}$ with $\E\tr\bS=m$ the entropy is at most $N^2\log m+c$ (the maximiser has a density proportional to $e^{-N^2\tr\bS/m}$), and here $m=T(N+\E\tr\bH\tR\bH^{\herm})$. On the other hand, given $\tR$ the matrix $\bS$ has the law of $\bY_1\bY_1^{\herm}+\bZ_2\bZ_2^{\herm}$ with $\bZ_2\in\C^{N\times(T-N)}$ a noise block independent of $\bY_1$, so $h(\bS\mid\tR)\ge h(\bZ_2\bZ_2^{\herm})\ge\frac{N^2}{2}\log(T-N)-c$ by (P6), the constants $\Delta_{N,T-N}$ being bounded.

\emph{Step 2: splitting.} Let $\delta_T=T^{-2/5}$, $\mathsf{B}_T=\{\bR:\|\bR-\Rnu\|\le\delta_T\}$, $\pi=\Pr(\tR\in\mathsf{B}_T)$, and let $P_1$, $P_2$ be the conditional laws of $\bX$ given $\tR\in\mathsf{B}_T$ and given $\tR\notin\mathsf{B}_T$; both are right-unitarily invariant. Since $I(\bX;\bY)\le\pi I(P_1)+(1-\pi)I(P_2)+h_{\mathrm b}(\pi)$, with $h_{\mathrm b}$ the binary entropy, and the cost term is linear,
\begin{equation}\label{eq:mix}
\mathsf{L}(P_{\bX})\le\pi\mathsf{L}(P_1)+(1-\pi)\mathsf{L}(P_2)+h_{\mathrm b}(\pi)\le\log\bigl(e^{\mathsf{L}_1}+e^{\mathsf{L}_2}\bigr)
\end{equation}
whenever $\mathsf{L}(P_i)\le\mathsf{L}_i$, the last step being the maximisation over $\pi$.

\emph{Step 3: the far part.} For $P_2$, \eqref{eq:B1} and \eqref{eq:growth} give $\mathsf{L}(P_2)\le I(\tR;\bS)+T\ell^\star-\kappa_1T\,\E\min\{\|\tR-\Rnu\|^2,\|\tR-\Rnu\|\}$. On the support of $P_2$, where $x=\|\tR-\Rnu\|>\delta_T$, an elementary case distinction ($x\le1$ and $x>1$) shows that $\min\{x^2,x\}\ge\frac14\delta_T^2+\frac12\delta_T^2x$ once $\delta_T\le1$. With \eqref{eq:B2}, $\E\tr\tR\le\tr\Rnu+\sqrt M\,\E\|\tR-\Rnu\|\le P+\sqrt M\,\E\|\tR-\Rnu\|$ and $\sup_{y\ge0}\{N^2\log(1+cy)-\beta y\}\to0$ as $\beta=\frac12\kappa_1T\delta_T^2\to\infty$, we get
\begin{equation}\label{eq:far}
\mathsf{L}(P_2)\le T\ell^\star(\nu)-\tfrac14\kappa_1T^{1/5}+\tfrac{N^2}{2}\log T+c_1=:\mathsf{L}_2 .
\end{equation}

\emph{Step 4: the near part.} Let $P_1$ be right-unitarily invariant with $\tR\in\mathsf{B}_T$ almost surely, and let $T$ be so large that $\delta_T\le\varrho$. Put $\mR=\E\tR$, $\mA=\bH\mR\bH^{\herm}$, $\overline{\bB}=\bI+\mA$ and let $\bm\Sigma$ be the covariance operator of $\sqrt T(\tR-\mR)$, so that $\Tr\bm\Sigma\le4T\delta_T^2$. By \eqref{eq:gramMI} and \eqref{eq:hG},
\begin{multline}\label{eq:nearsplit}
I(\bX;\bY)=\bigl[h(\bS)-h(\bS_0)\bigr]\\
+(T-N)\bigl[\E\log\det\bS-\E\log\det\bS_0\bigr].
\end{multline}
(a) \emph{Entropies.} By Lemma~\ref{lem:moments}, $\Cov(\bS)=T(\cV_{\mA}+\cH\bm\Sigma\cH^*)$, and a Gaussian law maximises entropy for a given covariance, so $h(\bS)\le\frac12\log\det(2\pi eT(\cV_{\mA}+\cH\bm\Sigma\cH^*))$. With (P6), $h(\bS)-h(\bS_0)\le\frac12\log\det(\cV_{\mA}+\cH\bm\Sigma\cH^*)+o(1)$.

(b) \emph{Log-determinants.} Let
\begin{equation*}
\widetilde{\bD}=(T\overline{\bB})^{-1/2}(\bS-T\overline{\bB})(T\overline{\bB})^{-1/2}=\bD_{\mathrm n}+\bD_{\mathrm s},
\end{equation*}
where $\bD_{\mathrm s}=\overline{\bB}^{-1/2}\cH(\tR-\mR)\overline{\bB}^{-1/2}$ is a function of $\tR$ with $\|\bD_{\mathrm s}\|\le c\,\delta_T$ and $\bD_{\mathrm n}$ has conditional mean zero given $\tR$ and conditional moments $\E[\|\bD_{\mathrm n}\|^{2m}\mid\tR]\le c_mT^{-m}$ (given $\tR$, $\bS-\E[\bS\mid\tR]$ is a sum of $T$ independent centred terms with bounded moments, as in the proof of Lemma~\ref{lem:logdet}). The inequality $\log(1+x)\le x-\frac{x^2}{2}+\frac{x^3}{3}$, $x>-1$, applied to the eigenvalues of $\widetilde{\bD}$, gives
\begin{equation*}
\E\log\det\bS\le N\log T+\log\det\overline{\bB}-\tfrac12\E\tr\widetilde{\bD}^2+\tfrac13\E\tr\widetilde{\bD}^3,
\end{equation*}
with $\E\tr\widetilde{\bD}^2=T^{-1}\Tr(\cB_{\mA}^{-1}(\cV_{\mA}+\cH\bm\Sigma\cH^*))$ by Lemma~\ref{lem:moments}. In $\E\tr\widetilde{\bD}^3$ the term $\E\tr(\bD_{\mathrm s}^2\bD_{\mathrm n})$ vanishes, $|\E\tr\bD_{\mathrm s}^3|\le c\,\delta_T^3$, $\E\tr\bD_{\mathrm n}^3=O(T^{-2})$, and $\E\tr(\bD_{\mathrm s}\bD_{\mathrm n}^2)=T^{-1}\E\tr(\bD_{\mathrm s}[\mathbf{F}(\tR)-\mathbf{F}(\mR)])=O(\delta_T^2/T)$, where $T^{-1}\mathbf{F}(\tR)=\E[\bD_{\mathrm n}^2\mid\tR]$ is a smooth function of $\tR$ and we used $\E\bD_{\mathrm s}=0$. Hence $(T-N)\E\tr\widetilde{\bD}^3=O(T\delta_T^3)=O(T^{-1/5})$. Since $\frac NT\Tr(\cB_{\mA}^{-1}(\cV_{\mA}+\cH\bm\Sigma\cH^*))=O(T^{-4/5})$, this and \eqref{eq:noiselogdet} give
\begin{multline*}
(T-N)\bigl[\E\log\det\bS-\E\log\det\bS_0\bigr]\le(T-N)\log\det\overline{\bB}\\
-\tfrac12\Tr\bigl(\cB_{\mA}^{-1}(\cV_{\mA}+\cH\bm\Sigma\cH^*)\bigr)+\tfrac{N^2}{2}+o(1).
\end{multline*}
(c) \emph{Rate.} Adding (a) and (b) in \eqref{eq:nearsplit} and using $N\log\det\overline{\bB}=\frac12\log\det\cB_{\mA}$, $T\log\det\overline{\bB}=T\,C(\mR)$ and the definitions \eqref{eq:gdiv} and \eqref{eq:DSigma},
\begin{equation}\label{eq:nearrate}
I(\bX;\bY)\le T\,C(\mR)-D_{\mR}(\bm\Sigma)+o(1).
\end{equation}
(d) \emph{Cost.} The segment from $\mR$ to $\tR$ lies in $\mathsf{B}_T\subset\mathsf{U}$. A third-order Taylor expansion of $\nu c$ at $\mR$, with $\E(\tR-\mR)=0$ and the bound $K$ on the third derivative, gives $\nu\,\E\,c(\tR)\ge\nu c(\mR)+\frac{\nu}{2T}\langle\nabla^2c(\mR),\bm\Sigma\rangle-\frac43K\delta_T^3$; the trace term of $g$ is linear.

(e) \emph{Conclusion for $P_1$.} Since $T\delta_T^3\to0$, (c), (d), \eqref{eq:growth} and (P5) yield
\begin{align}
\mathsf{L}(P_1)&\le T f_\nu(\mR)-\bigl[D_{\mR}(\bm\Sigma)+\tfrac\nu2\langle\nabla^2c(\mR),\bm\Sigma\rangle\bigr]+o(1)\notag\\
&\le T\ell^\star(\nu)-\Gamma(\nu)-\kappa_1T\|\mR-\Rnu\|^2\notag\\
&\qquad+L\|\mR-\Rnu\|+o(1)\notag\\
&\le T\ell^\star(\nu)-\Gamma(\nu)+\frac{L^2}{4\kappa_1T}+o(1)=:\mathsf{L}_1 .\label{eq:near}
\end{align}

\emph{Step 5.} By \eqref{eq:mix}, \eqref{eq:far} and \eqref{eq:near}, $\mathsf{L}(P_{\bX})\le\mathsf{L}_1+\log(1+e^{\mathsf{L}_2-\mathsf{L}_1})$, and $\mathsf{L}_2-\mathsf{L}_1\to-\infty$ because $\Gamma(\nu)\le\bar\kappa$. Together with \eqref{eq:Ldef} this proves $T\,V_T(\nu)\le T\ell^\star(\nu)-\Gamma(\nu)+o(1)$. \hfill$\blacksquare$

The exponent in $\delta_T=T^{-2/5}$ is dictated by two requirements: $T\delta_T^3\to0$, so that third-order terms are negligible on $\mathsf{B}_T$, and $T\delta_T^2\to\infty$ faster than $\log T$, so that the far part loses against the near part in \eqref{eq:mix}. The logarithmic form of the mixture bound matters: the cruder bound $h_{\mathrm b}(\pi)\le\log2$ would cost a constant per block, which is the order of $\Gamma$. Note also that the converse uses no limit theorem: its ingredients are the maximum-entropy property of the Gaussian law, the exact moments of Lemma~\ref{lem:moments}, an elementary inequality for the logarithm and the explicit entropy of the central Wishart law (P6). Lemmas~\ref{lem:eclt} and~\ref{lem:logdet} enter the achievability part only, through Theorem~\ref{thm:kappa}.

\subsection{Proof of Proposition~\ref{prop:dither} and Achievability in Theorem~\ref{thm:second}}

Let $r_0$, $\bar s$ and $K$ be as in Proposition~\ref{prop:dither}; the remainders below depend on $(\bR,\bm\Sigma,c)$ only through these constants. Let $\mathbb{L}$ be the range of $\bm\Sigma$, of dimension $d\le M^2$. If $d=0$ the input is semi-unitary and the claim is Theorem~\ref{thm:kappa}; let $d\ge1$. Let $\bW_0\sim\cN(0,\bm\Sigma)$ on $\mathbb{L}$, $\chi=\langle\bW_0,\bm\Sigma^{-1}\bW_0\rangle$, which is chi-square distributed with $d$ degrees of freedom, $\mathsf{E}_T=\{\|\bW_0\|\le T^{1/10}\}$, $\pi_T=\Pr(\mathsf{E}_T^{\mathrm c})$, and let $\bW$ have the law of $\bW_0$ given $\mathsf{E}_T$. Since $\|\bW_0\|^2\le\bar s\chi$, both $\pi_T$ and $\E[\chi;\mathsf{E}_T^{\mathrm c}]$ decay faster than any power of $T$. By symmetry $\E\bW=0$, and the covariance of $\bW$ is $\bm\Sigma_T=\bm\Sigma^{1/2}\mathcal{J}_T\bm\Sigma^{1/2}$, where $\mathcal{J}_T$, the covariance of $\bm\Sigma^{-1/2}\bW$ on $\mathbb{L}$, satisfies
\begin{equation}\label{eq:JT}
\|\mathcal{J}_T-\mathcal{I}\|\le\frac{\pi_T+\E[\chi;\mathsf{E}_T^{\mathrm c}]}{1-\pi_T}\ \to\ 0 .
\end{equation}
For $T^{-2/5}\le r_0/2$, $\tR=\bR+T^{-1/2}\bW\succ0$ and $\|\tR-\bR\|\le T^{-2/5}$.

\emph{Power and cost.} $\E\tr\tR=\tr\bR$, and by Taylor's formula $\E\,c(\tR)=c(\bR)+\frac{1}{2T}\langle\nabla^2c(\bR),\bm\Sigma_T\rangle+\vartheta$ with $|\vartheta|\le\frac K6T^{-6/5}$. By \eqref{eq:JT}, $|\langle\nabla^2c(\bR),\bm\Sigma_T-\bm\Sigma\rangle|\le K\bar s\,\|\mathcal{J}_T-\mathcal{I}\|\to0$. This is \eqref{eq:dithercost}.

\emph{Rate.} By \eqref{eq:decomp}, $I(\bX;\bY)=I(\bW;\bS)+T\,\E\,C(\tR)-\E\,\kT(\bH\tR\bH^{\herm})$. (a) Theorem~\ref{thm:kappa} and the uniform continuity of $\kappa$ on compact sets give $\E\,\kT(\bH\tR\bH^{\herm})=\kappa(\bA)+o(1)$. (b) By (P3) and a third-order Taylor expansion of $C$, whose derivatives are bounded on bounded sets, $T\,\E\,C(\tR)=T\,C(\bR)-\frac12\Tr(\cB_{\bA}^{-1}\cH\bm\Sigma_T\cH^*)+O(T^{-1/5})$. (c) For any linear estimator $\widehat{\bW}$ of $\bW$ from $\bS$, $I(\bW;\bS)\ge h(\bW)-h(\bW-\widehat{\bW})\ge h(\bW)-\frac12\log\det_{\mathbb{L}}(2\pi e\,\mathcal{E})$, $\mathcal{E}$ being the error covariance. By Lemma~\ref{lem:moments}, $\Cov(\bS)=T(\cV_{\bA}+\cH\bm\Sigma_T\cH^*)$ and $\Cov(\bW,\bS)=\sqrt T\,\bm\Sigma_T\cH^*$, so the best linear estimator has $\mathcal{E}=\bm\Sigma_T-\bm\Sigma_T\cH^*(\cV_{\bA}+\cH\bm\Sigma_T\cH^*)^{-1}\cH\bm\Sigma_T$ and $\det_{\mathbb{L}}\mathcal{E}=\det_{\mathbb{L}}\bm\Sigma_T/\det(\mathcal{I}+\cV_{\bA}^{-1}\cH\bm\Sigma_T\cH^*)$. Moreover,
\begin{equation}\label{eq:truncentropy}
h(\bW)\ge\tfrac12\log\det\nolimits_{\mathbb{L}}(2\pi e\bm\Sigma)+\log(1-\pi_T)-\frac{\E[\chi;\mathsf{E}_T^{\mathrm c}]}{2(1-\pi_T)},
\end{equation}
because the density of $\bW$ is that of $\bW_0$ divided by $1-\pi_T$ on $\mathsf{E}_T$ and $\E[\chi;\mathsf{E}_T]=d-\E[\chi;\mathsf{E}_T^{\mathrm c}]$. The last two terms of \eqref{eq:truncentropy} vanish as $T\to\infty$, and $\log\det_{\mathbb{L}}\bm\Sigma_T-\log\det_{\mathbb{L}}\bm\Sigma=\log\det\mathcal{J}_T\to0$ by \eqref{eq:JT}. Hence $I(\bW;\bS)\ge\frac12\log\det(\mathcal{I}+\cV_{\bA}^{-1}\cH\bm\Sigma_T\cH^*)-o(1)$. In (b) and (c), $\bm\Sigma_T$ may be replaced by $\bm\Sigma$ at the cost of a further $o(1)$, again by \eqref{eq:JT}. Adding (a)--(c) and using \eqref{eq:identity},
\begin{equation*}
I(\bX;\bY)\ge T\,C(\bR)-D_{\bR}(\bm\Sigma)-o(1).
\end{equation*}
This proves Proposition~\ref{prop:dither}. Now let $(\nu,c)\in\mathcal{K}$, $\bR=\Rnu$ and $\bm\Sigma=\bm\Sigma_\nu$, and apply the proposition to the cost $\nu c$, with $\bar s=4\bar\kappa/\mu$ by (P5). The input has power $\tr\Rnu\le P$, and its rate and cost give $T\,V_T(\nu)\ge T\ell^\star(\nu)-\Gamma(\nu)-o(1)$ uniformly over $\mathcal{K}$, which completes the proof of Theorem~\ref{thm:second}. \hfill$\blacksquare$

\subsection{Proof of Corollary~\ref{cor:boundary}}

(i) Relation \eqref{eq:paramcost} is \eqref{eq:dithercost} for the cost $\nu c$, with $\bR=\Rnu$ and $\bm\Sigma=\bm\Sigma_\nu$. The input \eqref{eq:dither} has power $\tr\Rnu\le P$, sensing cost $\eps_T(\nu)$ and, by \eqref{eq:ditherrate}, rate at least $C(\Rnu)-D_{\Rnu}(\bm\Sigma_\nu)/T-o(1/T)$; this bounds $R_T(\eps_T(\nu))$ from below. For the upper bound, $R_T(\eps)\le V_T(\nu)+\nu\eps$ for every $\eps$, and by Theorem~\ref{thm:second} and \eqref{eq:paramcost}
\begin{align*}
V_T(\nu)&+\nu\,\eps_T(\nu)=\ell^\star(\nu)+\nu c(\Rnu)\\
&\quad-\frac1T\Bigl[\Gamma(\nu)-\frac\nu2\bigl\langle\nabla^2c(\Rnu),\bm\Sigma_\nu\bigr\rangle\Bigr]+o\Bigl(\frac1T\Bigr)\\
&=C(\Rnu)-\frac1T\,D_{\Rnu}(\bm\Sigma_\nu)+o\Bigl(\frac1T\Bigr),
\end{align*}
because $\ell^\star(\nu)=C(\Rnu)-\nu c(\Rnu)$ and $\Gamma(\nu)=D_{\Rnu}(\bm\Sigma_\nu)+\frac\nu2\langle\nabla^2c(\Rnu),\bm\Sigma_\nu\rangle$. All remainders are uniform over $\mathcal{K}$.

(ii) For every $\nu\ge0$, $R_T(\eps)\le V_T(\nu)+\nu\eps$. At $\nu=\nu_\eps$, Theorem~\ref{thm:second} and $\ell^\star(\nu_\eps)+\nu_\eps\eps=R_{\mathrm{out}}(\eps)$ give $R_T(\eps)\le R_{\mathrm{out}}(\eps)-\Gamma(\nu_\eps)/T+o(1/T)$.

For the reverse inequality, $R_T$ is concave and nondecreasing, hence continuous in the interior of its domain, where $R_T(\eps)=\inf_{\nu\ge0}\{V_T(\nu)+\nu\eps\}$. The function $\psi_T(\nu)=V_T(\nu)+\nu\eps-R_{\mathrm{out}}(\eps)$ is convex, and $\psi_T(\nu)=\psi_\infty(\nu)-g_T(\nu)/T$ with $\psi_\infty(\nu)=\ell^\star(\nu)+\nu\eps-R_{\mathrm{out}}(\eps)\ge0$ and $g_T=T(\ell^\star-V_T)\ge0$. Fix $\eta>0$ such that Assumption~\ref{ass:reg} holds on $[\nu_\eps-\eta,\nu_\eps+\eta]$; by Lemma~\ref{lem:regular}(a) the prices of this interval form a regular family. By uniqueness of the minimiser, $\psi_\infty(\nu_\eps\pm\eta)>0$, while $g_T$ is bounded on the interval by Theorem~\ref{thm:second}. For large $T$ the convex function $\psi_T$ is therefore positive at $\nu_\eps\pm\eta$ and nonpositive at $\nu_\eps$, so its infimum is attained inside the interval, and
\begin{multline*}
T\bigl(R_T(\eps)-R_{\mathrm{out}}(\eps)\bigr)=T\inf_\nu\psi_T(\nu)\\
\ge-\sup_{|\nu-\nu_\eps|\le\eta}g_T(\nu)\ \to\ -\sup_{|\nu-\nu_\eps|\le\eta}\Gamma(\nu),
\end{multline*}
by the uniformity in Theorem~\ref{thm:second}. Since $\Gamma$ is continuous at $\nu_\eps$, by (P5), the continuity of $\nu\mapsto\Rnu$ and the continuity of the objective of \eqref{eq:Gamma} in $\nu$, letting $\eta\to0$ gives \eqref{eq:boundary}. \hfill$\blacksquare$

\subsection{Proof of Corollary~\ref{cor:corner}}

The first statement is the second with $\mathcal{C}=\{c\}$, by Lemma~\ref{lem:regular}(a). Let $\mathsf{E}=[e_1,e_2]\subset(0,\infty)$, $e\in\mathsf{E}$, $c\in\mathcal{C}$, $\eps_T=c(\bR_\star)+e/T$ and $\kappa_\star=\kappa(\bH\bR_\star\bH^{\herm})$; if $\kappa_\star=0$ then $\bH=0$ and there is nothing to prove. Since $\Rnu=\bR_\star$ for every $\nu>0$, $\ell^\star(\nu)=C(\bR_\star)-\nu c(\bR_\star)$, and $\Gamma(\nu)=\min_{\bm\Sigma\succeq0}\{D_{\bR_\star}(\bm\Sigma)+\frac\nu2\langle\nabla^2c(\bR_\star),\bm\Sigma\rangle\}$ is a minimum of affine functions of $\nu$: it is concave and nondecreasing in $\nu$, with $0\le\Gamma(\nu)\le D_{\bR_\star}(0)=\kappa_\star$. Put $G(\nu)=\Gamma(\nu)-\nu e$. By Lagrangian duality for the convex program \eqref{eq:Gammatilde}, which has the strictly feasible point $\bm\Sigma=0$ \cite{boyd2004},
\begin{equation*}
\sup_{\nu>0}G(\nu)=\widetilde\Gamma(e).
\end{equation*}

\emph{Upper bound.} Let $0<\eta<\kappa_\star$ and $\mathsf{N}_\eta=[\eta/e_2,\kappa_\star/e_1]$. For $\nu>\kappa_\star/e$, $G(\nu)<0\le G(\eta/e)+\eta$; for $\nu<\eta/e$, $G(\nu)\le\Gamma(\eta/e)=G(\eta/e)+\eta$. Hence $\max_{\nu\in\mathsf{N}_\eta}G(\nu)\ge\widetilde\Gamma(e)-\eta$. For every $\nu$, $R_T(\eps_T)\le V_T(\nu)+\nu\eps_T$, so by Theorem~\ref{thm:second}, uniformly over $\nu\in\mathsf{N}_\eta$, $c\in\mathcal{C}$ and $e\in\mathsf{E}$,
\begin{align*}
T\bigl[R_T(\eps_T)-C(\bR_\star)\bigr]&\le T\bigl[V_T(\nu)-\ell^\star(\nu)\bigr]+\nu e\\
&=-G(\nu)+o(1).
\end{align*}
With the best $\nu\in\mathsf{N}_\eta$ this gives $T[R_T(\eps_T)-C(\bR_\star)]\le-\widetilde\Gamma(e)+\eta+o(1)$.

\emph{Lower bound.} Let $0<\eta'<e_1/2$, $e'=e-\eta'$ and let $\bm\Sigma'$ be a minimiser of \eqref{eq:Gammatilde} at $e'$. With $\mu$ the constant of the regular family $\{(1,c):c\in\mathcal{C}\}$, $\Tr\bm\Sigma'\le2e_2/\mu$. By Proposition~\ref{prop:dither}, the inputs \eqref{eq:dither} with $(\bR_\star,\bm\Sigma')$ have power $\tr\bR_\star\le P$, cost at most $c(\bR_\star)+e'/T+o(1/T)\le\eps_T$ for large $T$, and rate at least $C(\bR_\star)-\widetilde\Gamma(e')/T-o(1/T)$, uniformly. The function $\widetilde\Gamma$ is convex and nonincreasing with $\widetilde\Gamma(0)=\kappa_\star$, so $\widetilde\Gamma(e')\le\widetilde\Gamma(e)+2\kappa_\star\eta'/e_1$. Hence $T[C(\bR_\star)-R_T(\eps_T)]\le\widetilde\Gamma(e)+2\kappa_\star\eta'/e_1+o(1)$.

Letting $T\to\infty$ and then $\eta,\eta'\to0$ proves \eqref{eq:corner} with the stated uniformity. \hfill$\blacksquare$

\section{Proofs for Section~\ref{sec:closed}}\label{app:closed}

\subsection{The Covariance-Level Optimum}

Let $\bK=\bV^{\herm}\bR\bV$ and let $\bR'$ be obtained from $\bR$ by deleting the off-diagonal entries of $\bK$. By Hadamard's inequality, $C(\bR)=\log\det(\bI+\bm\Lambda^{1/2}\bK\bm\Lambda^{1/2})\le\sum_k\log(1+g_kK_{kk})=C(\bR')$ with $\bm\Lambda=\diag(g_k)$; the diagonal entries of $(\bK+\delta\bI)^{-1}$ are at least $(K_{kk}+\delta)^{-1}$, so $c(\bR')\le c(\bR)$; and $\tr\bR'=\tr\bR$. Hence the maximum of $\ell_\nu$ is attained at a matrix that is diagonal in the basis $\bV$. For $\nu>0$, $\ell_\nu$ is strictly concave, since $\bR\mapsto\tr(\bR+\delta\bI)^{-1}$ is strictly convex, so the maximiser is unique. Its Hessian form is $\nabla^2c(\bR)[\bW,\bW]=2\kappa_{\mathrm s}\tr(\bB_\delta^{-1}\bW\bB_\delta^{-1}\bW\bB_\delta^{-1})$ with $\bB_\delta=\bR+\delta\bI$, which at $\Rnu$ and for $\bW=\bV\bm\Theta\bV^{\herm}$ equals
\begin{equation}\label{eq:hessmodes}
2\kappa_{\mathrm s}\sum_{k,l}\frac{|\Theta_{kl}|^2}{b_k^2b_l}=\kappa_{\mathrm s}\sum_{k,l}\eta_{kl}|\Theta_{kl}|^2
\end{equation}
after symmetrisation in $(k,l)$; it is positive definite.

\subsection{Proof of Proposition~\ref{prop:wf}}

Let $\bH\bV=\bU\bm\Lambda_0$ with $\bU$ unitary and $\bm\Lambda_0\in\R^{N\times M}$ carrying $\sqrt{g_k}$ on its diagonal. Then $\mA_\nu=\bU\diag(a_k)\bU^{\herm}$ (with $a_k=0$ beyond $\min(M,N)$) and $\cH(\bV\bm\Theta\bV^{\herm})=\bU\bm\Lambda_0\bm\Theta\bm\Lambda_0^{\top}\bU^{\herm}$, whose $(k,l)$ entry in the basis $\bU$ is $\sqrt{g_kg_l}\,\Theta_{kl}$. In the mode coordinates of $\Hm{M}$ and the corresponding coordinates of $\Hm{N}$ in the basis $\bU$, the maps $\cH^*\cV_{\mA}^{-1}\cH$ and $\cH^*\cB_{\mA}^{-1}\cH$ are therefore diagonal with entries $g_kg_l/(1+a_k+a_l)$ and $\gamma_{kl}$, and by \eqref{eq:hessmodes} so is $\nabla^2c(\Rnu)$, with entries $\kappa_{\mathrm s}\eta_{kl}$.

\emph{Diagonal covariances suffice.} Let $\bm\Sigma\succeq0$ and let $\bm\Sigma'$ be its diagonal part in mode coordinates. The linear term of \eqref{eq:Gamma} is the same for both. In $D_{\Rnu}(\bm\Sigma)=\frac12[\Tr(\cB^{-1}\mathcal{K})-N^2-\log\det(\cB^{-1}\mathcal{K})]$ with $\mathcal{K}=\cV+\cH\bm\Sigma\cH^*$, the trace depends on the diagonal of $\mathcal{K}$ in these coordinates only, and $\log\det(\cB^{-1/2}\mathcal{K}\cB^{-1/2})$ is at most the sum of the logarithms of its diagonal entries by Hadamard's inequality. Hence $D_{\Rnu}(\bm\Sigma')\le D_{\Rnu}(\bm\Sigma)$.

\emph{Scalar problems.} For a mode-diagonal $\bm\Sigma$ with variances $\sigma^2_{kl}$, the operator $\cB^{-1}(\cV+\cH\bm\Sigma\cH^*)$ is diagonal with entries $\tau^0_{kl}+\gamma_{kl}\sigma^2_{kl}$ for $k,l\le\min(M,N)$ and $1$ otherwise, so the objective of \eqref{eq:Gamma} is
\begin{equation*}
\sum_{k,l}\Bigl[\tfrac12\phi\bigl(\tau^0_{kl}+\gamma_{kl}\sigma^2_{kl}\bigr)+\tfrac{\nu\kappa_{\mathrm s}}{2}\eta_{kl}\sigma^2_{kl}\Bigr].
\end{equation*}
Each summand is convex in $\sigma^2_{kl}\ge0$. If $\gamma_{kl}=0$ it is minimised at $\sigma^2_{kl}=0$. Otherwise its derivative $\frac12\gamma_{kl}(1-1/\tau)+\frac12\nu\kappa_{\mathrm s}\eta_{kl}$, $\tau=\tau^0_{kl}+\gamma_{kl}\sigma^2_{kl}$, vanishes at $\tau=\gamma_{kl}/(\gamma_{kl}+\nu\kappa_{\mathrm s}\eta_{kl})$, and the constraint $\sigma^2_{kl}\ge0$ gives \eqref{eq:wf}. Finally $(1-\tau^0_{kl})/\gamma_{kl}=p_kp_l$, which is \eqref{eq:share}, and $\tau_{kl}<1$ for $\nu>0$. Condition \eqref{eq:freeze} is $\gamma_{kl}/(\gamma_{kl}+\nu\kappa_{\mathrm s}\eta_{kl})\le\tau^0_{kl}$ rewritten with $(1-\tau^0_{kl})/\tau^0_{kl}=a_ka_l/(1+a_k+a_l)$. \hfill$\blacksquare$

\subsection{Proof of Corollary~\ref{cor:iso} and of \eqref{eq:Gammahigh}}

For $\bH^{\herm}\bH=g\bI$ the function $\ell_\nu$ is invariant under unitary conjugation and strictly concave, so $\Rnu=p\bI$ for every $\nu>0$ and every $\delta>0$, and all $M^2$ real mode coordinates have the same parameters $\tau^0$, $\gamma=(1-\tau^0)/p^2$ and $\eta=2/b^3$. The factor $\kappa_{\mathrm s}$ rescales the CRB axis, $R_T(\eps)$ for the cost $\kappa_{\mathrm s}c$ being $R_T(\eps/\kappa_{\mathrm s})$ for the cost $c$; it therefore suffices to take $\kappa_{\mathrm s}=1$. For every compact $\mathsf{N}\subset(0,\infty)$ and every $\delta_0<\infty$ the pairs $(\nu,\tr(\,\cdot+\delta\bI)^{-1})$ with $\nu\in\mathsf{N}$ and $0<\delta\le\delta_0$ form a regular family: (i) of Definition~\ref{def:regular} holds with $r_0=p$, and (ii), (iii) follow as in the proof of Lemma~\ref{lem:regular}(b). Moreover $\eps_{\min}(1+u/T)=c(p\bI)+e/T$ with $e=uM/b$, which stays in a compact subset of $(0,\infty)$ when $\delta\le\delta_0$. In \eqref{eq:Gammatilde}, mode-diagonal covariances suffice as in the proof of Proposition~\ref{prop:wf}; the objective $\frac12\sum_{k,l}\phi(\tau^0+\gamma\sigma^2_{kl})$ is convex and symmetric in the variances and the constraint $\frac{\eta}{2}\sum_{k,l}\sigma^2_{kl}\le e$ is symmetric, so equal variances are optimal: $\sigma^2=\min\{p^2,\,eb^3/M^2\}=\min\{p^2,ub^2/M\}$, the cap being the Wishart level at which $\phi$ vanishes. The uniform form of Corollary~\ref{cor:corner} gives \eqref{eq:iso}.

For \eqref{eq:Gammahigh}: as $g_k\to\infty$, $\tau^0_{kl}\to0$ and $\gamma_{kl}p_kp_l=a_ka_l/((1+a_k)(1+a_l))\to1$, so all modes are active, $\tau_{kl}\to(1+\nu\kappa_{\mathrm s}\eta_{kl}p_kp_l)^{-1}$ and $\nu\kappa_{\mathrm s}\eta_{kl}\sigma^2_{kl}\to(1-\tau_{kl})$. The summand of \eqref{eq:Gammawf} tends to $\frac12[\phi(\tau_{kl})+1-\tau_{kl}]=-\frac12\log\tau_{kl}$. \hfill$\blacksquare$

\subsection{Proof of Proposition~\ref{prop:finite}}

Both schemes are of the form covered by Theorem~\ref{thm:gram}(iii), so $I(\bX;\bY)=I(\tR;\bS)+\E[T\,C(\tR)-\kT(\bH\tR\bH^{\herm})]$ by \eqref{eq:decomp} and \eqref{eq:kT}, and $I(\tR;\bS)\ge0$. It remains to show $I(\tR;\bS)\ge f(\sigma^2)-\Delta$. Let $\bm\Theta$ be the fluctuation, supported on the span $\mathbb{L}$ of the coordinates with positive variance, and let $\bm\Sigma_{\bm\Theta}$ be its covariance; we identify $\bm\Theta$ with $\bV\bm\Theta\bV^{\herm}\in\Hm{M}$. As in the proof of Proposition~\ref{prop:dither}, since $\E\tR=\Rnu$,
\begin{multline}\label{eq:lmmsegen}
I(\tR;\bS)\ge h(\bm\Theta)-\tfrac12\log\det\nolimits_{\mathbb{L}}(2\pi e\bm\Sigma_{\bm\Theta})\\
+\tfrac12\log\det\bigl(\mathcal{I}+\cV_{\mA}^{-1}\cH\bm\Sigma_{\bm\Theta}\cH^*\bigr),
\end{multline}
and for a mode-diagonal covariance with variances $\sigma^2_{kl}$ the last term is $f(\sigma^2)$ by the diagonal form of $\cH^*\cV_{\mA}^{-1}\cH$.

(a) The event $\mathsf{G}$ is convex and symmetric, so the conditioned $\bm\Theta$ has mean zero and its covariance is dominated by that of the unconditioned Gaussian, $\bm\Sigma_{\bm\Theta}\preceq\bm\Sigma$: the restriction of a Gaussian measure to a convex set does not increase the variance of any linear functional \cite[Sec.~5]{brascamp1976}. The right-hand side of \eqref{eq:lmmsegen} equals $h(\bm\Theta)-\frac12\log\det_{\mathbb{L}}(2\pi e\,\mathcal{E})$ with $\mathcal{E}=(\bm\Sigma_{\bm\Theta}^{-1}+\cH^*\cV_{\mA}^{-1}\cH)^{-1}$, which is monotone in $\bm\Sigma_{\bm\Theta}$; replacing $\bm\Sigma_{\bm\Theta}$ by $\bm\Sigma$ therefore gives a valid lower bound, and \eqref{eq:truncentropy} with $\mathsf{G}$ in place of $\mathsf{E}_T$ bounds $h(\bm\Theta)-\frac12\log\det_{\mathbb{L}}(2\pi e\bm\Sigma)$ from below by $-\Delta$.

(b) The matrix \eqref{eq:sw} is positive semidefinite because $\diag(p(1-w))\succeq0$ and $\mathbf{W}_T\succeq0$, and $\E\mathbf{W}_T=\bI$ gives $\E\tR=\Rnu$. Its fluctuation is $\sqrt T\,\bD_w(\mathbf{W}_T-\bI)\bD_w$, supported on the $m\times m$ block of indices with $w_k>0$; there $\mathbf{W}_T$ restricts to an $m\times m$ complex Wishart matrix with $T$ degrees of freedom, whose orthonormal coordinates are uncorrelated with variance $1/T$. Hence the mode variances are $w_kw_lp_kp_l$. The map $\bm\Theta\mapsto\bD_w\bm\Theta\bD_w$ changes $h(\bm\Theta)$ and $\frac12\log\det_{\mathbb{L}}(2\pi e\bm\Sigma_{\bm\Theta})$ by the same amount, so the first two terms of \eqref{eq:lmmsegen} equal $h(\mathbf{W}_T)-\frac{m^2}{2}\log(2\pi e/T)=-\Delta_{m,T}$. The stated formula follows from the density $(\det\mathbf{S})^{T-m}e^{-\tr\mathbf{S}}/(\pi^{m(m-1)/2}\prod_i\Gamma(T-i+1))$ of $\mathbf{S}=T\mathbf{W}_T$ in the coordinates $(S_{ii},\mathrm{Re}\,S_{ij},\mathrm{Im}\,S_{ij})$ \cite{goodman1963}, $\E\log\det\mathbf{S}=\sum_{i=1}^{m}\psi(T-i+1)$, $\E\tr\mathbf{S}=mT$, and the factor $2^{m(m-1)/2}$ between these coordinates and orthonormal ones. \hfill$\blacksquare$

\section*{Acknowledgment}
As IEEE policy requires, the author discloses the use of content generated by artificial intelligence (AI). The AI system Claude (Anthropic) generated content in every section of this paper. \emph{Results:} the statements, the proofs and the programs on which the paper rests were produced by Claude, in interactive sessions that the author guided. The research notes, including the notes on the literature, and the technical guidance in these sessions came in part from the author and in part from Claude. \emph{Text:} the abstract, all sections and appendices, the tables and the list of references were written by Claude in December 2026, from these notes and programs and from the result files of the programs; the figures were drawn from the same files. The model Claude Fable~5.2 then revised the text and did the work described next. \emph{Proofs:} the system checked every proof, and where it found a gap it wrote the text that closes the gap. This concerns Definition~\ref{def:regular} and the uniform form of Theorem~\ref{thm:second}, of Proposition~\ref{prop:dither} and of Corollaries~\ref{cor:corner} and~\ref{cor:iso}, which admits costs that depend on $T$; Lemma~\ref{lem:regular}; part~(i) of Corollary~\ref{cor:boundary}; Lemma~\ref{lem:alternant} and steps 2 to 4 in the proof of Proposition~\ref{prop:highsnr}; the constants in the proofs of Appendix~\ref{app:second}; the proof of Lemma~\ref{lem:outer}; the statement of Corollary~\ref{cor:miso}; and Remark~\ref{rem:scope}(b),~(d). \emph{Computations:} the system reran the programs behind the tables and figures of Section~\ref{sec:numerics}, compared their output with the stored results, completed Table~\ref{tab:highsnr} and evaluated the limit of \cite{du2026} for the cases of that table. \emph{Literature:} the system carried out the literature search for Section~\ref{sec:intro}, compared the paper with \cite{liu2023isit,xiong2024icassp,xiong2024torch,mohajer2025,lu2024,shao2026,yang2026,du2026,guo2025icc,guo2026twc,guo2026amp}, wrote the comparisons with \cite{du2026} in Remark~\ref{rem:xiong} and with \cite{guo2025icc,guo2026twc,guo2026amp} in Section~\ref{sec:intro}, and checked the bibliographic data of the references. The author is responsible for the content of the paper.

\end{document}